\documentclass[11pt]{article}
\usepackage[margin=1in]{geometry}
\usepackage{amsmath,amssymb,booktabs,siunitx,graphicx}
\usepackage[table,dvipsnames]{xcolor}
\definecolor{priorwork}{gray}{0.90}

\usepackage[colorlinks=true,allcolors=blue!60!black]{hyperref}
\usepackage{orcidlink}
\usepackage{authblk}

\usepackage{caption}
\DeclareSIUnit\angstrom{\text {Å}}
\title{Fault-Tolerant Resource Estimates for the Complete Orbital Spaces
of Cytochrome P450 and FeMoco}

\author[1]{Michael Streif\orcidlink{0000-0002-7509-4748}\thanks{Corresponding author: \href{mailto:michael.streif@boehringer-ingelheim.com}{michael.streif@boehringer-ingelheim.com}}}
\author[1]{Gian-Luca R.~Anselmetti\orcidlink{0000-0002-8073-3567}}
\author[1]{Matthias Degroote\orcidlink{0000-0002-8850-7708}}
\author[1]{Nikolaj Moll\orcidlink{0000-0001-5645-4667}}
\author[1]{Raffaele Santagati\orcidlink{0000-0001-9645-0580}}
\author[2]{Markus R. Hermann}
\author[2]{Christofer S. Tautermann\orcidlink{0000-0002-6935-6940}}
\affil[1]{Quantum Lab, Boehringer Ingelheim, 55218 Ingelheim am Rhein, Germany}
\affil[2]{Medicinal Chemistry, Boehringer Ingelheim Pharma GmbH \& Co. KG, 88397 Biberach an der Ri{\ss}, Germany}

\date{\today}

\begin{document}
\maketitle

\begin{abstract}
\noindent
Fault-tolerant quantum resource estimates for molecules are almost always
reported for small active-space models. However, the dynamic correlation outside them
matters for chemistry, and a scheme that recovers it is worth using
only if it costs less than encoding the full space. That full-space cost has not been computed beyond a few hundred orbitals, because the standard construction of the
double-factorized Hamiltonian needs the dense four-index integral tensor. Here
we combine a matrix-free pivoted Cholesky decomposition of the atomic-orbital
integrals with an eigendecomposition of the Gram matrix of the Cholesky
vectors, which is much smaller than the supermatrix and recovers its
eigenvectors, into a pipeline that never forms a four-index object. The Cholesky factors also
provide an alternative first factorization with a lower one-norm. With this method we cost the complete orbital spaces of P450 Compound~I up to cc-pVQZ, the FeMoco model up to def2-TZVP and a model series that grows P450 from its 43-atom model into a more realistic protein surrounding. To our knowledge these are the first computed estimates for complete Gaussian
orbital spaces of transition-metal complexes at this size. We find that the complete space of P450 costs three orders of
magnitude more than its largest published active space, which sets the budget
that a scheme recovering the dynamic correlation outside the active space has to
stay below. We also compare the Gaussian-orbital estimates for P450 in the three
basis sets with estimates for a first-quantized plane-wave algorithm. Matched on the
Hartree--Fock total energy and on the Hartree--Fock spin gaps of Compound~I, the plane-wave cost approaches the Gaussian cost as the basis set grows, at far fewer logical qubits.
\end{abstract}

\section{Introduction}

Electronic structure calculations are frequently cited as the area in which
quantum computing is most likely to deliver industrial value first, and drug design
is among their most prominent applications~\cite{Santagati2024}. Binding
affinities, reaction barriers and metabolic transformations all depend on
molecular energies, and evaluating these accurately with classical methods
becomes increasingly expensive as system size grows. The cytochrome P450 enzymes, which metabolize the majority of drugs, are an important target for such calculations, as their reactive intermediate,
Compound~I, combines a strongly correlated iron--oxo center with closely spaced
spin states that are difficult to describe reliably with classical methods. As a second system we use FeMoco, the iron--molybdenum cofactor at the active site
of nitrogenase, the enzyme that reduces atmospheric nitrogen to ammonia. It is
unrelated to drug design, but its cluster of seven iron atoms and one
molybdenum atom is strongly correlated, and since Ref.~\cite{Reiher2017} it
has been one of the canonical benchmarks for quantum resource estimates in
chemistry~\cite{vonBurg2021,Lee2021}.

Quantum phase estimation is the canonical fault-tolerant algorithm for
ground-state energy calculations of electronic structure problems. In its
qubitized form the Hamiltonian enters through a block encoding
$\mathcal B[\hat H/\lambda]$, a unitary acting on the system register together with an
ancilla register whose top-left block is $\hat H/\lambda$, where $\lambda$ is
the one-norm of the linear combination of unitaries used to represent it.
Phase estimation is then run on the walk operator
$W = (2\lvert 0\rangle\!\langle 0\rvert - \mathbf 1)\,\mathcal B[\hat H/\lambda]$, the
block encoding followed by a reflection about the ancilla zero state, whose
eigenphases are $\pm\arccos(E_i/\lambda)$, with $E_i$ the eigenvalues of
$\hat H$~\cite{Low2019,Poulin2018,Babbush2018}. The one-norm $\lambda$ bounds the
spread of the Hamiltonian's spectrum. Resolving the energy to $\Delta E$
takes $\lceil\pi\lambda/(2\Delta E)\rceil$ applications of
$W$~\cite{Lee2021,vonBurg2021}. The total cost is therefore a product of
two factors: how many walk steps are needed, which is set by $\lambda$, and how
expensive one block encoding is, which is set by the representation chosen for
$\hat H$. Reducing either has driven a decade of algorithmic work, through
sparse qubitization~\cite{Berry2019}, single~\cite{Berry2019} and
double~\cite{vonBurg2021,Lee2021} factorization, and tensor
hypercontraction~\cite{Lee2021}.

The focus of that effort has been small active-space models, for good reason.
Fault-tolerant quantum computers will for the foreseeable future have a limited
number of logical qubits available, and an active space isolates the strongly
correlated core, which is where quantum computers are most expected to help. However, a calculation in
an active space does not account for dynamic correlation outside it, and that
correlation has to be recovered somehow. For the P450 model system that correlation changes the result
qualitatively. In a density-matrix renormalization group calculation on the
43-orbital active space G, the doublet lies only $0.02\,\mathrm{kcal\,mol^{-1}}$
below the quartet and the sextet $42.7\,\mathrm{kcal\,mol^{-1}}$ above
both~\cite{Goings2022}. Adding dynamic correlation by perturbation theory can make
the sextet the lowest-energy spin state in some of the smaller active spaces,
and the correction is not accurate enough to tell which of the doublet and
quartet lies lower~\cite{Goings2022}.

Classically the remaining correlation is recovered by perturbative
corrections such as CASPT2 or
NEVPT2~\cite{Andersson1990,Angeli2001}, which are built on top of the
active-space result and need only its reduced density matrices, or by tailored
coupled cluster~\cite{Veis2016}. Density-matrix embedding~\cite{Knizia2012}
reaches the remainder differently, by solving a fragment inside a bath that
stands for the environment. On a quantum computer, the virtual quantum subspace expansion has been proposed~\cite{Takeshita2020}, but its cost
has not been estimated at the fault-tolerant level for a system of this size. The central issue is that phase
estimation returns a single energy, not the density matrices that correction schemes
require. Measuring them would carry a high sampling cost~\cite{Huggins2022, Steudtner2023}. Downfolding methods~\cite{Bauman2019} avoid the need for density
matrices but change the Hamiltonian that must be encoded. Another alternative is quantum-enhanced
auxiliary-field quantum Monte Carlo, which uses a trial state prepared in an active
space to guide a classical calculation over the full orbital
space~\cite{Huggins2022afqmc, Amsler2023,Kiser2024,Nappi2026,Jiang2026}, but comes with high sampling and classical post-processing costs. All of these schemes are worth their additional computational cost only if
their total cost is lower than the cost of running quantum phase estimation on
the full space.

That full-space cost has not been computed for any molecule beyond a few
hundred orbitals. The
largest published active space for cytochrome P450 Compound~I includes 58 of
the 500 orbitals in the cc-pVDZ basis~\cite{Goings2022}, while the Reiher FeMoco
Hamiltonian~\cite{Reiher2017} includes 54 of the 1151 orbitals in its parent
def2-TZVP basis~\cite{Weigend2005}.
For P450 the only published
full-space figure is an extrapolation of tensor-hypercontraction resource estimates from
the active-space series to 500 orbitals, about \num{9000} logical qubits and
$1.5\times10^{12}$ Toffoli gates~\cite{Goings2022}. Beyond these two systems, the largest complete
orbital space costed so far has 282 orbitals, for Li-ion battery electrolyte
molecules such as ethylene carbonate and LiPF$_6$ in cc-pVTZ, with the same
double factorization as here~\cite{Kim2022}. Periodic estimates in Bloch orbitals exploit a
translational symmetry that single molecules usually lack~\cite{Rubin2023}. A direct
computation of the full space was never performed for a practical reason: the standard route to
the double-factorized Hamiltonian builds the four-index tensor and diagonalizes
its matrix form, and at 500 orbitals those objects run to hundreds of gigabytes
of memory.

In this work we compute the full-space numbers directly. The construction rests
on two observations: First, the supermatrix built from the electronic integrals is positive
semidefinite in any basis, so a pivoted Cholesky decomposition may be run over
atomic-orbital integrals, requiring only the residual diagonal and one column at
a time in memory. Such matrix-free decompositions are long established in classical
quantum chemistry~\cite{Beebe1977,Koch2003,Aquilante2007,Folkestad2019}. Second, the
resource estimate needs the eigenvectors of the supermatrix, the object whose size rules out the standard route. The Cholesky decomposition writes the
supermatrix as $M=B^{\top}B$, with a factor array $B$ of only $R$ rows, one
per Cholesky vector, so its eigenvectors follow from the $R\times R$ Gram
matrix $BB^{\top}$ instead. That is the singular-value decomposition of $B$,
and at 500 orbitals the Gram matrix holds only $0.4\,\mathrm{GB}$.

Computing the full space in cc-pVDZ, cc-pVTZ and cc-pVQZ also shows how the
cost grows toward the complete-basis-set limit. We compare those
double-factorization results with resource
estimates for the plane-wave algorithm of Su et al.~\cite{Su2021} in first
quantization.  The
two representations differ in how the cost grows as resolution is added. In a Gaussian basis
resolution comes from adding orbitals, and every orbital adds two qubits, one per
spin, to the register and makes a walk step more expensive. In plane waves it comes from one more bit in the momentum register, which doubles the resolution along each Cartesian direction and multiplies the number of plane waves by eight, but adds only three qubits per electron.

We report resource estimates for the complete orbital spaces of two canonical benchmark systems used in the quantum computing literature,
P450 Compound~I and FeMoco. We find that in cc-pVDZ the complete space of P450 costs about three thousand
times its largest published active space in Toffoli count. We also find
that, matched in accuracy, the plane-wave cost approaches the Gaussian cost from cc-pVDZ to cc-pVQZ. As a by-product of the pipeline, the Cholesky vectors can be used
directly as the first factorization, which lowers the one-norm by a factor of
two to three.

Section~\ref{sec:method} sets out the
pipeline that makes the computation possible at these orbital counts, and
Section~\ref{sec:systems} summarizes the systems, basis sets and molecular models costed.
Section~\ref{sec:results} provides the results of the complete orbital space in a
Gaussian basis, how it compares with the largest published active space, and how it grows as the basis and the molecular model are enlarged.
Section~\ref{sec:gauge} treats the Cholesky vectors as an alternative first
factorization, and Section~\ref{sec:planewave} costs the
same molecule in the first-quantized plane-wave representation and compares the
two at matched accuracy.

\section{Efficient large-scale double factorization}\label{sec:method}

The electronic structure Hamiltonian in a basis of $N$
real orthonormal spatial orbitals $\{\phi_p\}$ is
\begin{equation}
  \hat H = \sum_{pq\sigma}h_{pq}\,
    a^{\dagger}_{p\sigma}a_{q\sigma}
  + \frac12\sum_{pqrs}\sum_{\sigma\tau}(pq|rs)\,
    a^{\dagger}_{p\sigma}a^{\dagger}_{r\tau}a_{s\tau}a_{q\sigma},
  \label{eq:ham}
\end{equation}
where $a^{\dagger}_{p\sigma}$ and $a_{p\sigma}$ create and annihilate an
electron of spin $\sigma$ in the spatial orbital $\phi_p$, $h_{pq}$ collects the kinetic and
nuclear-attraction terms, the constant nuclear repulsion is omitted throughout,
and
\begin{equation}
  (pq|rs) = \iint \phi_p(\mathbf r_1)\phi_q(\mathbf r_1)\,
    \frac{1}{|\mathbf r_1-\mathbf r_2|}\,
    \phi_r(\mathbf r_2)\phi_s(\mathbf r_2)\,
    \mathrm d\mathbf r_1\,\mathrm d\mathbf r_2
\end{equation}
are the two-electron integrals in chemists' notation. The standard double factorization construction starts from Eq.~\eqref{eq:ham}. It treats the two-electron integrals as a matrix indexed by orbital pairs, $M_{(pq),(rs)} = (pq|rs)$,
which we call the supermatrix. Collecting its eigenvectors, reshaped into
$N\times N$ matrices and scaled by the square roots of their eigenvalues, gives
the first factorization $(pq|rs)=\sum_{n=1}^{R}A^{(n)}_{pq}A^{(n)}_{rs}$ at
rank $R=\operatorname{rank}(M)$, under which the two-body term of
Eq.~\eqref{eq:ham} is a sum of $R$ squared one-body operators plus a one-body
term that reordering the operators into these squares produces. Diagonalizing each factor,
$A^{(n)}=U_n\operatorname{diag}\bigl(e^{(n)}\bigr)U_n^{\dagger}$, is the second
factorization and turns each square into a square of occupation numbers,
\begin{equation}
    \hat V = \frac12\sum_{n=1}^{R}\Bigl(\sum_{pq\sigma}A^{(n)}_{pq}
      a^{\dagger}_{p\sigma}a_{q\sigma}\Bigr)^{\!2}
  = \frac12\sum_{n=1}^{R}U_n\Bigl(\sum_{p\sigma}e^{(n)}_{p}
      n_{p\sigma}\Bigr)^{\!2}U_n^{\dagger},
  \label{eq:df1}
\end{equation}
with $n_{p\sigma}=a^{\dagger}_{p\sigma}a_{p\sigma}$. Eigenvalues failing
$\bigl(\sum_{k'}|e^{(n)}_{k'}|\bigr)|e^{(n)}_k| > \tau_{\mathrm{DF}}$ are
discarded~\cite{vonBurg2021,Lee2021}, resulting in $\Xi$ retained eigenvectors spread over $L\le R$ factors.

Under the Jordan--Wigner map $n_{p\sigma}=(1-Z_{p\sigma})/2$ each square of
Eq.~\eqref{eq:df1} carries a one-body component as well. Both one-body pieces
are absorbed into the one-body term~\cite{vonBurg2021,Lee2021} and give the
second and third terms of $T$ below.
The one-norm then separates as
\begin{equation}
  \lambda_1 = \textstyle\sum_i|\epsilon_i(T)|,\quad
  T_{pq} = h_{pq} - \tfrac12\textstyle\sum_l (pl|lq) + \sum_l (ll|pq),
  \qquad
    \lambda_2 = \tfrac14\sum_{n=1}^{L}\Bigl(\sum_{k\,\mathrm{kept}}
    |e^{(n)}_k|\Bigr)^{\!2},
  \label{eq:lambda}
\end{equation}
with $\epsilon_i(T)$ the eigenvalues of the $N\times N$ matrix $T$ and
$\lambda = \lambda_1 + \lambda_2$ the double-factorized one-norm. 

From $N$, $\lambda$, $L$ and $\Xi$, together with the two circuit-synthesis
precisions $\chi$ and $\beta$, we compute the Toffoli count and the number of
logical qubits that phase estimation needs to reach a given target accuracy
$\Delta E$. The precision $\chi$ is the number of bits that encode the
coefficients of the linear combination of unitaries, and $\beta$ is the number
of bits that encode the rotation angles. We set $\chi = 10$ and $\beta = 20$ in
all main tables. These are the values used in earlier active-space estimates~\cite{Goings2022},
so our results are directly comparable with the published ones. Alongside them
we give the values of $\chi$ and $\beta$ that a worst-case error bound requires
at the one-norms reached here, derived in Appendix~\ref{app:precision}.

Obtaining the numbers $L$, $\Xi$ and $\lambda$ is the expensive part. Performing the first and
second factorizations directly comes with three costs: building the integral
tensor of size $\mathcal O(N^4)$, the $\mathcal O(N^5)$ operations of the
four-index transformation and the $\mathcal O(N^6)$ diagonalization of the
supermatrix. At cc-pVDZ with $N=500$ the supermatrix alone takes
$126\,\mathrm{GB}$ and at cc-pVQZ with $N=2043$ it takes $35\,\mathrm{TB}$. The way around all three costs is a pivoted Cholesky decomposition of the supermatrix represented in atomic-orbital integrals instead of molecular-orbital integrals, from whose factors the eigendecomposition is recovered afterwards.

A Cholesky decomposition requires its matrix to be positive semidefinite.
Symmetry alone does not guarantee this, but the supermatrix is positive
semidefinite in atomic and molecular orbitals alike, because the Coulomb
interaction of a charge distribution with itself is never negative. For real
basis functions $\{\phi_\mu\}$, orthonormal or not, and any
coefficient array $c_{\mu\nu}$ defining a pair density
$\rho_c=\sum_{\mu\nu}c_{\mu\nu}\phi_\mu\phi_\nu$,
\begin{equation}
  \sum_{\mu\nu\lambda\sigma}c_{\mu\nu}c_{\lambda\sigma}(\mu\nu|\lambda\sigma)
  = \iint \frac{\rho_c(\mathbf r_1)\rho_c(\mathbf r_2)}{|\mathbf r_1-\mathbf r_2|}
    \,\mathrm d\mathbf r_1\mathrm d\mathbf r_2 \ \ge\ 0,
  \label{eq:psd}
\end{equation}
which is the electrostatic self-energy of the charge cloud $\rho_c$ and can never be negative.
Since Eq.~\eqref{eq:psd} holds in any basis, we use atomic-orbital integrals instead of molecular-orbital integrals for building the supermatrix.

Another important ingredient is to use the pivoted form of the Cholesky
decomposition~\cite{Beebe1977,Koch2003}. Pivoting means that the order in which rows and columns are eliminated is chosen while the
decomposition runs, not fixed in advance. We choose each pivot greedily. At
step $k$, we select the index $p$ of the largest entry $M^{(k)}_{pp}$ on the
diagonal of the residual matrix $M^{(k)}$, which is what remains of $M$ after
the first $k-1$ steps of the decomposition, that is, after the $k-1$ factors
found so far are subtracted. The residual matrix is again a Gram matrix of
charge distributions and therefore still positive semidefinite, so its largest
diagonal entry bounds every other entry, and this pivoting choice removes the
largest remaining error first. Following the standard
pivoted Cholesky update, column $p$ of $M^{(k)}$ then gives the new factor
$\boldsymbol\ell_k$, and subtracting $\boldsymbol\ell_k\boldsymbol\ell_k^{\top}$
from $M^{(k)}$ gives the next residual. We never store the
residual matrix, because it is as large as $M$ itself. Instead, we rebuild the
one column each step needs from the original column and the factors already
computed,
\begin{equation}
  M^{(k)}[:,p] = M[:,p] - \sum_{j=1}^{k-1} \boldsymbol\ell_j \, \boldsymbol\ell_j[p],
  \label{eq:rebuild}
\end{equation}
where $\boldsymbol\ell_j[p]$ is the $p$-th entry of the factor $\boldsymbol\ell_j$.

We use this greedy pivoting rule for a numerical reason: atomic-orbital
pair densities are strongly linearly dependent, so eliminating in index order would reach a
near-null column early and divide by a vanishing diagonal. Taking the largest
residual diagonal instead finds the genuinely independent directions first, so
the number of steps measures how many of them there are rather than how large
the matrix is. We stop when $\max_i M^{(k)}_{ii}$ falls below
$\tau_{\mathrm{CD}}$. Because the largest diagonal entry bounds every other
entry, every entry of the residual matrix is then below $\tau_{\mathrm{CD}}$. This hyperparameter $\tau_{\mathrm{CD}}$ is an approximation the standard double
factorization workflow does not make, since the eigendecomposition factorizes
$M$ fully. It therefore has to
be chosen tight enough not to contribute to the reported error. We verify our choice of
$\tau_{\mathrm{CD}}=10^{-8}$ in Appendix~\ref{app:validation}, which also
reports the two decompositions, at cc-pVTZ and cc-pVQZ, that stopped slightly
above it.

In the atomic-orbital basis, the column $M[:,p]$ for a pivot $p=(\rho\sigma)$
holds the two-electron integrals $(\mu\nu|\rho\sigma)$ over all bra pairs
$\mu\nu$. PySCF~\cite{pyscf} computes these integrals one shell pair at a time.
A shell is the set of basis functions on one atom that share an angular
momentum and a set of primitive exponents. One call returns the integrals for
all bra pairs $\mu\nu$ against every orbital pair $\rho\sigma$ in one ket shell
pair. We call this set of columns a block. Its number of columns is the product
of the sizes of the two shells. In cc-pVDZ it ranges from 1 for a pair of $s$
shells to 120 for the pair of largest iron shells.

Because one call yields a whole block, we use the block fully before computing
another. We take as pivots all columns of the block whose residual diagonal
entry still exceeds $\tau_{\mathrm{CD}}$, in order of decreasing diagonal
entry, and only then return to the search over all columns. Otherwise the same
block would be computed again each time the search selected another of its
columns.

In cc-pVQZ and along the model series the factor array $B$, $377\,\mathrm{GB}$
at cc-pVQZ, is kept on disk, and every rebuild by Eq.~\eqref{eq:rebuild} reads
all of it. To read it less often, we compute at once the blocks that hold the
500 largest residual diagonal entries, up to a fixed number of columns, rebuild
all their columns in one pass over $B$ and take pivots from them in order of
decreasing diagonal entry until none exceeds $\tau_{\mathrm{CD}}$. The pivot order changes the result of the Cholesky decomposition, because a block also contains columns whose residual diagonal entry is not
the global maximum, so the factors differ from those of a strict single-column
search. Section~\ref{sec:gauge} quantifies this for the shell-block rule at cc-pVDZ. We have not compared the 500-largest rule with it.

Each step in the pivoted Cholesky routine consumes one column and produces one
factor. After $R$ steps the factors are collected as the rows of a
single array
$B\in\mathbb R^{R\times N_{\mathrm p}}$ with $M\approx B^{\top}B$, where $N_{\mathrm p}=N(N+1)/2$ is the number of distinct orbital pairs. The $R$ factors are then rotated to the molecular
orbital basis individually at $\mathcal O(RN^3)$ cost, with no $N^4$ array to store.

What remains is the third step, the eigendecomposition of the supermatrix. The
Cholesky decomposition gives $M\approx B^{\top}B$, where the $R$ rows of the
$R\times N_{\mathrm p}$ matrix $B$ are the Cholesky vectors
$\boldsymbol\ell_k$. The products $B^{\top}B\,\Pi$ and $B\,\Pi B^{\top}$, with $\Pi$
the diagonal weight defined below, have the same nonzero eigenvalues, so instead of the $N_{\mathrm p}\times N_{\mathrm p}$
supermatrix we diagonalize the $R\times R$ Gram matrix
\begin{equation}
  G = B\,\Pi\,B^{\top} = U\operatorname{diag}(\mathbf d)\,U^{\top}.
  \label{eq:gram}
\end{equation}
The diagonal matrix $\Pi$, with entry 1 for diagonal and 2 for off-diagonal
orbital pairs, accounts for the packed storage: each Cholesky vector holds a
symmetric $N\times N$ matrix with every off-diagonal element stored once, while
the inner product of two symmetric matrices counts that element twice. Row $k$
of $U^{\top}B$ is then the $k$-th eigenvector of the supermatrix in packed
storage, with eigenvalue $d_k$ and scaled by $\sqrt{d_k}$, which is the factor
$A^{(k)}$ of the first factorization. Every pivot of the Cholesky decomposition
is positive, so $B$ has rank $R$ and the $R$ eigenvalues $d_k$ are all the
nonzero eigenvalues of the supermatrix. The only approximation is the Cholesky
truncation, controlled by $\tau_{\mathrm{CD}}$. At $N = 500$ this replaces an
eigendecomposition with $126\,\mathrm{GB}$ of memory and $2\times10^{16}$
operations by one with $403\,\mathrm{MB}$ and $4\times10^{12}$ operations.

Equation~\eqref{eq:df1} constrains
the set $\{A^{(n)}\}$ in exactly two ways: it must reproduce the integrals, and
each $A^{(n)}$ must be real symmetric so that it can be diagonalized by an
orthogonal Givens network. Nothing requires the factors to be mutually
orthogonal or ordered by weight. After the rotation to molecular orbitals the rows of $B$ are already a valid first
factorization. The Gram step of Eq.~\eqref{eq:gram} is one particular choice within an exact
$O(R)$ gauge freedom, $A'^{(n)} = \sum_m O_{nm}A^{(m)}$, under which the total
Frobenius weight $\operatorname{tr}M=\sum_n\|A^{(n)}\|_F^2$ is invariant but the
one-norm is not. We refer to the two possible routes as the Gram route and the Cholesky route, and compare them
later in Section~\ref{sec:gauge}.

\section{Systems and basis sets}\label{sec:systems}
To test our pipeline we use the P450 Compound~I model system of Ref.~\cite{Goings2022}. The published system is the 43-atom oxo
model C$_{21}$H$_{15}$FeN$_4$OS, neutral, with 219 electrons. We write the Hamiltonian in the orbitals of the sextet ($2S=5$) solution, the
state Ref.~\cite{Goings2022} provides. The specific orbitals do not affect the resource
estimate, because on the Gram route rotating them within a basis leaves
$\lambda$, $L$ and $\Xi$ unchanged. The spin state enters only two checks, the
MP2 test of the truncation in Section~\ref{sec:results} and the spin gaps of
Section~\ref{sec:planewave}, where the accuracy of a basis is measured on the
gaps among the sextet, quartet and doublet. In the smallest basis studied here,
cc-pVDZ, we take the converged molecular-orbital coefficients of
Ref.~\cite{Goings2022} rather than converging our own. The 500 orbitals are then
the set from which the 58-orbital active space was selected, and the two costs
are comparable. In the two larger bases, where no published reference exists,
our orbitals come from a restricted open-shell Hartree--Fock calculation.

We estimate the quantum resources in two independent series of calculations. The first
enlarges the basis set at the geometry-fixed molecule through cc-pVDZ, cc-pVTZ and cc-pVQZ
on every atom~\cite{Dunning1989,Woon1993,Balabanov2005}. This series keeps the 43-atom model at the
geometry of Ref.~\cite{Goings2022}, which makes it comparable to the published active space. FeMoco, our second test system, is treated the same way in def2-SVP and def2-TZVP at
the geometry of Ref.~\cite{Reiher2017}, and is reported in Appendix~\ref{app:femoco}.
The second series varies the molecular model at a fixed cc-pVDZ basis. It is
built from a 221-atom cut of the protein by removing residues and heme
substituents step by step down to 43 atoms, and we name its nine models M43 to
M221 after their atom counts.
The smallest, M43, has the same molecular formula
as the published model, but its geometry is derived from the optimized structure of
M221, with only the cap hydrogens relaxed. The heavy atoms of
M43 and the published geometry differ
by a root-mean-square deviation of \SI{0.11}{\angstrom} after superposition, which is why the two 500-orbital rows of
Table~\ref{tab:main} are not identical. We visualize both series in Figure~\ref{fig:series} and provide more details about the setup of both series in Appendix~\ref{app:systems}. 

The model series extends M43, the iron--oxo core at the catalytic center of the
enzyme, step by step with the heme substituents and the amino acid residues nearest to the iron. The
protein environment influences the electronic structure of Compound~I through
electrostatic and polarization effects, which can change the relative stability
of its spin states and the reactivity of the iron--oxo center~\cite{Shaik2005}.
Most of the added atoms, however, are closed-shell and weakly correlated, and an actual
calculation aimed at the chemistry of the enzyme would include them through an
embedding or an active-space selection rather than in full. We compute no
spin-state energies along the series and use it to measure cost instead. It gives the resources the algorithm needs when
no orbital is left out, as the model grows from M43 toward a chemically
realistic representation of the enzyme. This cost is the baseline that any
embedding or active-space reduction has to beat, and its growth with the number
of orbitals shows how much such a reduction is worth.

\begin{figure}[tp]\centering
\includegraphics[width=\textwidth]{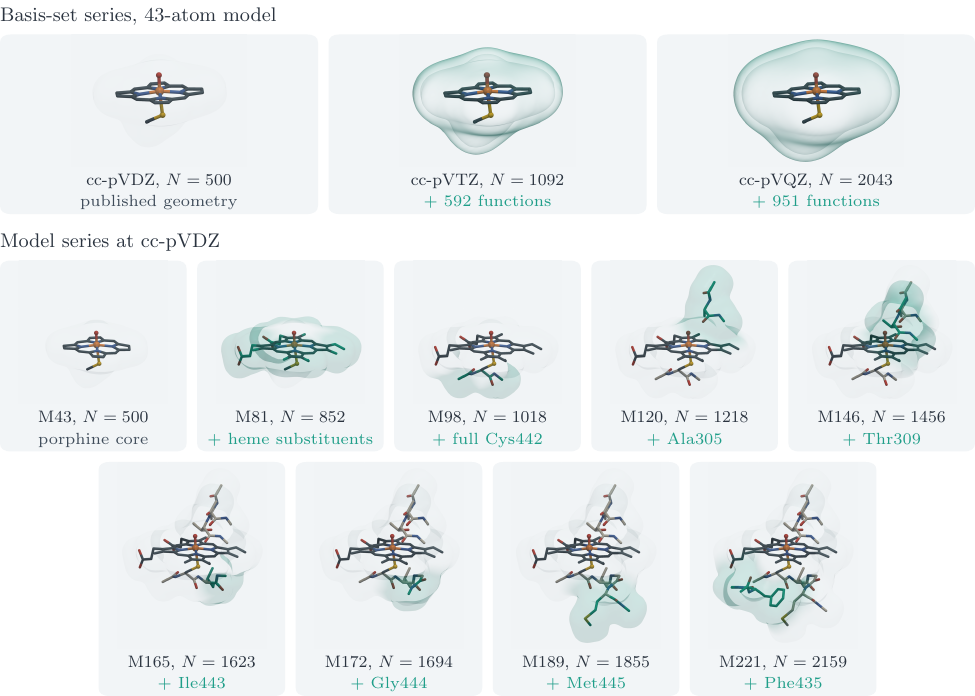}
\caption{The two series of calculations. Top, the basis-set series: the 43-atom
model at the geometry of Ref.~\cite{Goings2022} in cc-pVDZ, cc-pVTZ and
cc-pVQZ, in the orientation of the model series below, only heavy atoms displayed. The surface around the model grows with the basis set, and teal marks what each
basis adds to the next smaller one. Bottom, the model series in cc-pVDZ at the protein geometries, from M43 to M221, at one orientation
and scale, with hydrogen atoms not shown. Carbon atoms of the cofactor are
dark, those of residues present at smaller levels light, and those a level
adds to the next smaller one teal, as is the surface around them. The top
panels are drawn at a larger scale than the bottom ones.}
\label{fig:series}
\end{figure}

\section{Quantum resource estimates for the complete space}
\label{sec:results}

Since the only published full-space number for the P450 model system is an
extrapolation~\cite{Goings2022}, we first validate
our code against the active-space results that do exist. In Appendix~\ref{app:validation} we report those
checks piece by piece, and in Appendix~\ref{app:crossval} we compare the results of our 
pipeline against results from an OpenFermion reference implementation  on small molecules. We find that the Gram route reproduces the reference implementation in $L$, $\Xi$, $\lambda$ and the Toffoli count at every threshold $\tau_\mathrm{DF}$ on the published P450 model system data. 

With these checks we are now able to apply our pipeline to the larger spaces. In Table~\ref{tab:main} we report resource estimates of P450 up to 2159
orbitals, and in Appendix~\ref{app:femoco} we report the same numbers for FeMoco. Every row in the table is computed at a threshold
$\tau_{\mathrm{DF}}=10^{-3}$, the value Ref.~\cite{Goings2022} uses for six of its eight P450 active spaces. These full-space costs do not depend on the reference determinant, the spin state or the electron
count: within a given basis set, using the Gram route, rotating the orbital basis
leaves $\lambda$, $L$ and $\Xi$ unchanged, so any complete set of orthonormal
orbitals of that basis gives the same cost. In an active space this does not
hold, because which orbitals to keep is itself a modeling decision. The
reference determinant however enters the MP2 accuracy check below. We find that the full cc-pVDZ space of the 43-atom model of P450 requires a one-norm
$\lambda=\num{66390}\,\mathrm{Ha}$, $5.7\times10^{13}$ Toffoli gates and
\num{81203} logical qubits, against a one-norm of $471.7\,\mathrm{Ha}$,
$1.8\times10^{10}$ Toffoli gates and \num{4923} logical qubits for the
58-orbital active space. At an assumed \SI{1}{\micro\second} per Toffoli, the cc-pVDZ
figure of $5.7\times10^{13}$ Toffoli gates is about $1.8$ years, the cc-pVTZ figure
of $1.05\times10^{15}$ about $33$ years and the cc-pVQZ figure of
$1.13\times10^{16}$ about $360$ years in compute time.

\begin{table}[t]\centering
\caption{Resource estimates for P450 Compound~I, in both series of
Section~\ref{sec:systems}. The model block is the model series,
from M43 to M221, at the protein geometries of Section~\ref{sec:systems}. The basis block is
the 43-atom model at the geometry of Ref.~\cite{Goings2022}. The two blocks
do not share the exact molecular structure, which is why their 500-orbital rows differ.
Every row is at $\tau_{\mathrm{DF}}=10^{-3}$ and $\Delta E=1\,\mathrm{mHa}$,
$L$ is the first-factorization (outer) rank and $\Xi$ the number of
retained second-factorization eigenvectors. The shaded row is the largest
published active space, space~X of Ref.~\cite{Goings2022}, and the unshaded rows
are the full orbital spaces computed here. The last three columns
give the circuit-synthesis precisions that Eq.~\eqref{eq:precision} requires in the worst case
at each one-norm and the cost at them, against the default choice of
$(\chi,\beta)=(10,20)$. For the published row the default convention is the one
its reference uses, and the worst-case columns are our costing of it at
$(19,26)$. Logical qubits are given at the QROAM setting that minimizes the
Toffoli count, which makes them step rather than grow with the precision, as
Appendix~\ref{app:precision} explains.
Table~\ref{tab:qroam} gives the trade-off between the two counts. At the worst-case precisions each copy of the QROAM output register is wider,
so the Toffoli-optimal setting can use fewer copies and fewer qubits, as for
space X, M81 and M98.}
\label{tab:main}
\footnotesize
\setlength{\tabcolsep}{4.5pt}
\begin{tabular}{lrrrrrcrr}
\toprule
 & & & & \multicolumn{2}{c}{at $(\chi,\beta)=(10,20)$}
 & \multicolumn{3}{c}{at worst-case $(\chi,\beta)$}\\
\cmidrule(lr){5-6}\cmidrule(lr){7-9}
Orbitals & $L$ & $\Xi$ & $\lambda$ ($\mathrm{Ha}$)
 & Toffoli & qubits & $(\chi,\beta)$ & Toffoli & qubits\\
\midrule
\multicolumn{9}{l}{P450, double factorization: basis-set series, 43-atom model, geometry of Ref.~\cite{Goings2022}}\\
\rowcolor{priorwork} 58, space X~\cite{Goings2022} & \num{309} & \num{10948} & $471.7$ & $1.8\times10^{10}$ & \num{4923} & $(19,26)$ & $2.2\times10^{10}$ & \num{3341}\\
500 (cc-pVDZ) & \num{3318} & \num{1195451} & \num{66390} & $5.7\times10^{13}$ & \num{81203} & $(26,36)$ & $7.6\times10^{13}$ & \num{145283}\\
1092 (cc-pVTZ) & \num{7483} & \num{5925531} & \num{412107} & $1.05\times10^{15}$ & \num{351843} & $(29,40)$ & $1.60\times10^{15}$ & \num{701379}\\
2043 (cc-pVQZ) & \num{14303} & \num{21072995} & \num{1683018} & $1.13\times10^{16}$ & \num{1311833} & $(31,43)$ & $1.62\times10^{16}$ & \num{1410004}\\
\midrule
\multicolumn{9}{l}{P450, double factorization: model series in cc-pVDZ, protein geometries}\\
500 (M43) & \num{3311} & \num{1196904} & \num{66014} & $5.6\times10^{13}$ & \num{81203} & $(26,36)$ & $7.6\times10^{13}$ & \num{145283}\\
852 (M81) & \num{5660} & \num{3458404} & \num{178020} & $3.1\times10^{14}$ & \num{274557} & $(28,39)$ & $4.6\times10^{14}$ & \num{267832}\\
1018 (M98) & \num{6774} & \num{4936678} & \num{246849} & $5.6\times10^{14}$ & \num{328010} & $(28,39)$ & $8.4\times10^{14}$ & \num{319957}\\
1218 (M120) & \num{8101} & \num{7032315} & \num{337186} & $9.9\times10^{14}$ & \num{392413} & $(29,40)$ & $1.49\times10^{15}$ & \num{782269}\\
1456 (M146) & \num{9646} & \num{10028913} & \num{467661} & $1.79\times10^{15}$ & \num{469054} & $(29,41)$ & $2.7\times10^{15}$ & \num{958367}\\
1623 (M165) & \num{10816} & \num{12467307} & \num{573163} & $2.6\times10^{15}$ & \num{522828} & $(30,41)$ & $3.8\times10^{15}$ & \num{1068257}\\
1694 (M172) & \num{11281} & \num{13591259} & \num{621227} & $3.0\times10^{15}$ & \num{545690} & $(30,41)$ & $4.3\times10^{15}$ & \num{1114975}\\
1855 (M189) & \num{12344} & \num{16255045} & \num{729153} & $4.0\times10^{15}$ & \num{597534} & $(30,42)$ & $5.9\times10^{15}$ & \num{1250596}\\
2159 (M221) & \num{14402} & \num{22082364} & \num{974827} & $6.9\times10^{15}$ & \num{695426} & $(30,42)$ & $9.7\times10^{15}$ & \num{1455496}\\
\bottomrule
\end{tabular}
\end{table}

To test the truncation error, we measure the MP2
correlation-energy error it induces against the untruncated factors at various thresholds, see Appendix~\ref{app:thresholds} for the full sweep. At cc-pVDZ
that error is $+0.175$\,mHa at $\tau_{\mathrm{DF}}=10^{-3}$. Requiring the MP2 error to stay below
$\Delta E = 1\,\mathrm{mHa}$ would admit the looser threshold
$\tau_{\mathrm{DF}}=3\times10^{-3}$, with the Toffoli count lower by a factor
of $1.13$. Our figures are therefore mildly conservative. At the 58-orbital active space, where CCSD(T) is affordable, the same criterion also chooses $3\times10^{-3}$.

The total error of every quantum phase estimation output has three parts.
First, the truncation error, $+0.175\,\mathrm{mHa}$ on the 43-atom model in
cc-pVDZ. Second, the synthesis error. Discretizing the coefficients of the
linear combination to $\chi$ bits and the rotation angles to $\beta$ bits shifts
the encoded Hamiltonian by up to about $\lambda\,2^{-\chi}$ and
$2N\lambda\,2^{-\beta}$, where $2N$ is the number of rotations in one walk step.
At the default precisions $(\chi,\beta)=(10,20)$ these bounds exceed $\Delta E$
at the one-norms reached here, but they assume that the individual errors add
coherently. The active-space costings of Ref.~\cite{Goings2022}, which our pipeline
reproduces at these defaults, budget no synthesis error, so every
default-precision figure in this paper rests on that convention.
Table~\ref{tab:main} also gives the precisions the worst-case
bound requires, derived in Appendix~\ref{app:precision}. Third, phase estimation itself resolves the energy only to the chosen accuracy of $\Delta E=1\,\mathrm{mHa}$. With synthesis negligible, the truncation and phase-estimation parts sum to
$1.18\,\mathrm{mHa}$, inside the $1.6\,\mathrm{mHa}$ usually called chemical
accuracy. None of these parts includes the repetitions of phase estimation
that a small overlap of the initial state with the ground state requires,
which we discuss in the conclusions.

\begin{figure}[t]\centering
\includegraphics[width=\textwidth]{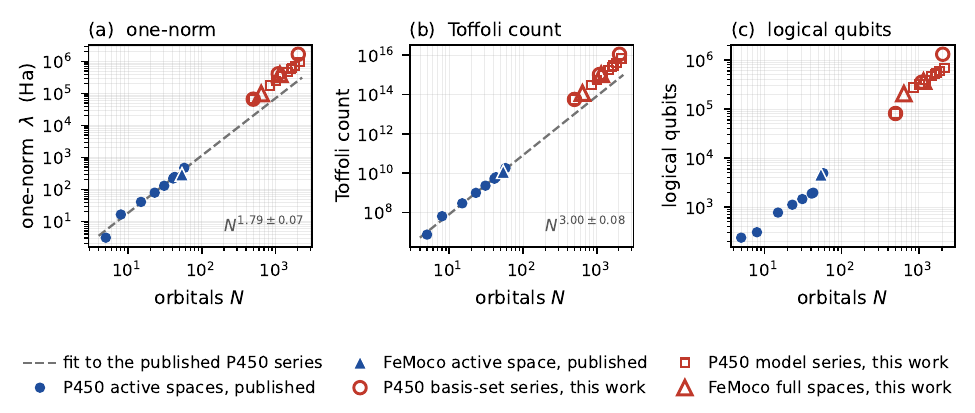}
\caption{One-norm, Toffoli count and logical qubit count for all systems
studied here, the qubit counts at the QROAM setting that minimizes the Toffoli
count (Appendix~\ref{app:precision}). Circles denote the P450 basis-set
series, squares the P450 model series and triangles FeMoco. Filled blue markers are
published active-space models and open red markers the full spaces computed
here. The P450 basis-set series
is at $N=500$, $1092$ and $2043$ (cc-pVDZ, cc-pVTZ, cc-pVQZ), the model series
runs from M43 at $N=500$, which lies on the cc-pVDZ point, to M221 at
$N=2159$, and the FeMoco
points at $N=54$ (Reiher~\cite{Reiher2017}), $N=641$ (def2-SVP) and $N=1151$
(def2-TZVP), which are reported in Appendix~\ref{app:femoco}. The dashed line is a
power law fitted to the six published P450 active spaces~\cite{Goings2022}
that report $\tau_{\mathrm{DF}}=10^{-3}$, $N=15$ to $58$. The two smallest, which
do not, are shown at their published values and left out of the fit. All full-space points are
at $\tau_{\mathrm{DF}}=10^{-3}$, as in Table~\ref{tab:main}.}
\label{fig:scaling}
\end{figure}

Table~\ref{tab:main} also provides data on how the cost grows along the two series of Section~\ref{sec:systems}. In the basis-set series we cost the same molecule in cc-pVDZ, cc-pVTZ and cc-pVQZ. Using a power law fit we find that the one-norm grows as $\lambda\propto N^{2.30}$ and the Toffoli count as
$N^{3.76}$. Those exponents agree with what is found
elsewhere for growth of the basis at a fixed molecule: $2.28$ and
$\sim\!3.8$ are what Ref.~\cite{Lee2021} reports for its continuum limit. Along the model series, where we hold the basis at
cc-pVDZ and grow the molecule from M43 to M221, the one-norm grows
as $N^{1.83}$ and the Toffoli count as $N^{3.28}$.

The computed values also test the only route to a full-space number so far, extrapolation from the active-space series. Reference~\cite{Goings2022} reports costings for eight nested active spaces at $N=5$, $8$, $15$, $23$,
$31$, $41$, $43$ and $58$ with single factorization, double factorization and
tensor hypercontraction. We fit the
double-factorization costings, which use the same factorization as
Table~\ref{tab:main}. The six from $N=15$ upward report the
$\tau_{\mathrm{DF}}=10^{-3}$ of Table~\ref{tab:main}, and a power law fitted to
those six at that threshold (Figure~\ref{fig:scaling}) gives
$\lambda\propto N^{1.79}$ and $\mathrm{Toffoli}\propto N^{3.00}$, predicting a
one-norm of $2.035\times10^{4}\,\mathrm{Ha}$ and $1.028\times10^{13}$ Toffoli gates
at $N=500$. The computed values are $6.639\times10^{4}\,\mathrm{Ha}$ and
$5.672\times10^{13}$, higher by factors of $3.26$ and $5.52$.

The full space contains not only more orbitals than an active space but also different ones, core orbitals and high-lying virtuals that an active space omits. To separate orbital count from orbital character we cost a nested series of
eleven spaces from $N=117$ to $N=500$ in a single consistent ordering, the
virtuals ordered by their MP2 natural-orbital occupation and truncated at
successively looser cuts. We find that the series follows no single power law: fitted over
$N=212$--$500$ it gives $\lambda\propto N^{2.25}$ and
$\mathrm{Toffoli}\propto N^{3.75}$, fitted over $N=117$--$212$ it gives
$N^{0.93}$ and $N^{2.57}$. Appendix~\ref{app:nested} gives the series and an explanation for the two different regimes.

Every figure so far comes from a single calculation in one basis. High-accuracy chemical predictions are made in the complete-basis-set limit, so a resource estimate reported in a single basis answers a narrower question than it may appear to,
and reaching that limit costs more than the largest basis in the sequence.
The full-space costs of one molecule in three bases make it possible to
estimate that cost.
Reaching the limit by the standard route means
extrapolating the correlation energy through the $X^{-3}$
law~\cite{Halkier1998}, with $X$ the cardinal number of the basis, $2$, $3$
and $4$ for cc-pVDZ, cc-pVTZ and cc-pVQZ, with the Hartree--Fock energy taken from the larger basis or from a three-point exponential~\cite{Feller1992}. Each
extrapolation costs two full-space calculations, dominated by the larger, and it is worse than
that sum because extrapolation amplifies the error of its inputs: for a
$\{T,Q\}$ pair $E_\infty = 1.730\,E_Q - 0.730\,E_T$, so independent errors of
equal magnitude $\delta$ propagate as
$\sqrt{1.730^2+0.730^2}\,\delta = 1.88\,\delta$, and $1.48\,\delta$ for a
$\{D,T\}$ pair. Each underlying energy must be resolved that much more tightly,
and since the walk-step count is linear in $\lambda/\Delta E$ the Toffoli budget
rises by the same factor. Applied to the rows of Table~\ref{tab:main}, a
$\{D,T\}$ extrapolation needs $1.6\times10^{15}$ Toffoli gates, $1.56$ times the
cc-pVTZ calculation alone, and a $\{T,Q\}$ extrapolation needs
$2.3\times10^{16}$, $2.05$ times the cc-pVQZ calculation alone, both at the
logical-qubit count of the larger basis.

\section{Cholesky vectors as the first factorization}
\label{sec:gauge}

All results reported so far used the Gram route, i.e. the eigendecomposition of the supermatrix  as the first
factorization, which is the standard choice. That choice is optimal in the
Eckart--Young~\cite{Eckart1936} sense, giving the smallest residual error at
any fixed rank, but that is optimality in rank and not in one-norm, inner rank
or gate count. However, both routes of Section~\ref{sec:method}, the Gram route and the Cholesky route, are exact factorizations of the same Hamiltonian, related by the gauge transformation $A'^{(n)}=\sum_m O_{nm}A^{(m)}$. In Table~\ref{tab:gauge}, we report the results of both routes and find that the Cholesky route is the cheaper choice.  The reasoning behind this is that the two factorizations of the Hamiltonian differ in cost because the
transformation does not preserve the one-norm. Within the two-body term it cannot change the total Frobenius weight $\operatorname{tr}M=\sum_n\|A^{(n)}\|_F^2$, but it does
change how that weight is distributed inside each factor. The two-body
one-norm $\lambda_2$ of Eq.~\eqref{eq:lambda} sums the absolute eigenvalues of
each factor and squares that sum. The Frobenius weight of a factor is the sum of
its squared eigenvalues, and at a fixed Frobenius weight the sum of absolute
eigenvalues grows with the number of eigenvalues of similar size. A supermatrix eigenvector is a charge distribution
spread over the whole molecule, so each of its factors has many comparable
eigenvalues. A Cholesky pivot column is the set of integrals
$(\mu\nu|\lambda\sigma)$ against one fixed pair $\lambda\sigma$, the matrix of
the Coulomb potential that the pair density $\phi_\lambda\phi_\sigma$ generates.
For a factor $A^{(n)}$ with eigenvalues $e^{(n)}_k$ the ratio
$(\sum_k|e^{(n)}_k|)^2/\sum_k(e^{(n)}_k)^2$ counts its eigenvalues of
comparable size. Because the total Frobenius weight $\sum_n\sum_k(e^{(n)}_k)^2$ is the same on both routes, the smaller one-norm of
the Cholesky route in Table~\ref{tab:gauge} means that this ratio is smaller
on average over its factors.

\begin{table}[t]\centering
\caption{The two first factorizations compared, every row at
$\tau_{\mathrm{DF}}=10^{-3}$.
Both are exact factorizations of the same Cholesky representation of the
integrals, taken at the same $\tau_{\mathrm{CD}}$, and carry the same rank $R$.
The Gram column is what Table~\ref{tab:main} reports. In the
shaded row it is the value published in Ref.~\cite{Goings2022}, which our
pipeline reproduces, while the Cholesky column is
ours throughout. The Cholesky route also retains far fewer second-factorization
eigenvectors $\Xi$ in the full spaces. The three
full-space rows are pivoted in the atomic-orbital basis, while the 58-orbital
row is pivoted in the Pipek--Mezey localized orbitals. The cc-pVDZ and
cc-pVTZ rows take pivots one shell block at a time, and the cc-pVQZ row takes
them from the blocks holding the 500 largest residual diagonal entries.}
\label{tab:gauge}
\footnotesize
\begin{tabular}{lrrrrrr}
\toprule
 & \multicolumn{2}{c}{$\lambda$ ($\mathrm{Ha}$)} & \multicolumn{2}{c}{Toffoli} & \multicolumn{2}{c}{$\Xi$}\\
\cmidrule(lr){2-3}\cmidrule(lr){4-5}\cmidrule(lr){6-7}
System / space & Gram & Cholesky & Gram & Cholesky & Gram & Cholesky\\
\midrule
\rowcolor{priorwork} 58, space X~\cite{Goings2022} & $471.7$ & $259.4$ & $1.8\times10^{10}$ & $7.7\times10^{9}$ & \num{10948} & \num{5361}\\
500 (cc-pVDZ) & \num{66390} & \num{33409} & $5.7\times10^{13}$ & $1.8\times10^{13}$ & \num{1195451} & \num{419710}\\
1092 (cc-pVTZ) & \num{412107} & \num{207007} & $1.05\times10^{15}$ & $3.4\times10^{14}$ & \num{5925531} & \num{2165169}\\
2043 (cc-pVQZ) & \num{1683018} & \num{734839} & $1.13\times10^{16}$ & $2.96\times10^{15}$ & \num{21072995} & \num{7670160}\\
\bottomrule
\end{tabular}
\end{table}

A common threshold $\tau_{\mathrm{DF}}$ does not give the Gram and the Cholesky
route the same energy error, so we calibrate the threshold of each route once,
on the 58-orbital space X, where CCSD(T) is affordable, and keep it fixed. The
$1\,\mathrm{mHa}$ rule of Section~\ref{sec:results} applied to the CCSD(T)
error selects $\tau_{\mathrm{DF}}=3\times10^{-3}$ on the Gram route and
$\tau_{\mathrm{DF}}=10^{-3}$ on the Cholesky route. On the full cc-pVDZ space they give $5.0\times10^{13}$
Toffoli gates on the Gram route and $1.8\times10^{13}$ on the Cholesky route, a
ratio of about $2.8$, see Table~\ref{tab:tofferr}.

As a check that does not rely on carrying the calibration from 58 to 500
orbitals, we also match the two routes directly on the full cc-pVDZ space, on
the supermatrix reconstruction error $\|M-M_{\mathrm t}\|_F$, with
$M_{\mathrm t}$ the supermatrix rebuilt from the retained factors, computed
exactly from $R\times R$ Gram matrices of the retained and discarded factors
without ever forming a four-index object. That measure is the norm in which the
eigendecomposition is the optimal fixed-rank approximation, so it is not a
measure chosen to favor the pivoted factors. At matched reconstruction error
the Cholesky route is cheaper in Toffoli count by $2.5$ to $3.2$ over errors
from $0.02$ to $1.0\,\mathrm{Ha}$, see Appendix~\ref{app:thresholds}, which
brackets the ratio of the calibrated thresholds.

The saving has a price, because a Cholesky one-norm is not a function of the Hamiltonian alone: the pivot search is greedy and depends on two choices, the orbital basis it
runs in and the number of columns it takes at once. The first choice matters
because the pivots are chosen by residual diagonal, and that diagonal depends
on the basis. At each step the
search looks only at a set of columns, the candidates, and takes the largest diagonal among them. Repeating the $N=500$ decomposition on the same
supermatrix in three different bases, with that set capped at $64$ columns in
all three so that only the basis differs, gives
$\lambda = \num{29813}\,\mathrm{Ha}$ in Pipek--Mezey~\cite{Pipek1989} localized orbitals,
$\num{29926}\,\mathrm{Ha}$ in atomic orbitals and
$\num{42693}\,\mathrm{Ha}$ in canonical molecular orbitals, with no change to
the Hamiltonian at all.

The second choice is the number of columns the search takes at once. PySCF returns
columns in shell blocks, and consuming a whole block avoids recomputing
it, but it also takes columns whose residual diagonal is no longer the largest
available, so a different rule selects different pivots. Holding the pivot
basis at atomic orbitals, the shell-block rule used at cc-pVDZ gives
$\num{33509}\,\mathrm{Ha}$ untruncated, against $\num{29926}\,\mathrm{Ha}$
when the block is cut off after $64$ columns, $10.7\%$ lower. Both are
approximations to the strict single-column rule, which re-selects a global pivot
after every column.

From a quantum computing perspective the saving comes from the same
decomposition, with no extra classical step, and gives up only canonicity. The eigendecomposition is a function of $M$ alone,
up to rotations within degenerate eigenspaces, while the Cholesky one-norm
depends on the basis and the blocking rule. We therefore report the
eigendecomposition as the benchmark convention.

The lower one-norm of the Cholesky route is one instance of a broader and well
known observation, that $\lambda$ depends on how the same Hamiltonian is
represented, and earlier work has used this freedom to lower it. Orbital
rotations~\cite{Koridon2021} change the basis the Hamiltonian is written in.
Compressed factorizations~\cite{Cohn2021,Oumarou2024,Rocca2024} and tensor
hypercontraction~\cite{Lee2021} fit the factors directly rather than taking a
fixed gauge, which lowers the one-norm at the price of a nonlinear optimization
and a result that is no longer a fixed function of the Hamiltonian. Cholesky
vectors themselves have served as a first factorization since the original
formulations~\cite{Motta2021} and in the classical compound decomposition of
Peng and Kowalski~\cite{Peng2017}. Here the Cholesky factors are a by-product
of the pipeline and need no fitting, and we compare them with the
eigendecomposition at matched error in complete orbital spaces.

\section{Comparison to first quantization in plane waves}
\label{sec:planewave}
The full-space costs of Section~\ref{sec:results} raise the question of how a
Gaussian basis in second quantization compares with plane waves in first
quantization for the same molecule. As set out in the introduction, the two
representations add resolution at different prices: a Gaussian basis adds
orbitals, each of which makes the register larger and every walk step more
expensive, while plane waves add bits to a momentum register, and the Toffoli
count of the first-quantized algorithm grows only sublinearly with the number
of plane waves~\cite{Su2021}. We therefore estimate the cost of the same
molecule in first quantization and compare how the costs of the two
representations grow as the required accuracy tightens.

In the first-quantized algorithm of Su et al.~\cite{Su2021} the register holds
the momentum of each of the $\eta$ electrons rather than the occupation of
each orbital, with $n_p$ bits per Cartesian component, so the basis is the
$(2^{n_p}-1)^3$ plane waves $\Omega^{-1/2}\exp(\mathrm i\mathbf k_{\mathbf
p}\cdot\mathbf r)$, with $\mathbf k_{\mathbf p}=2\pi\mathbf p/a$, of a cubic
momentum set in a periodic box of side $a$ and volume $\Omega=a^3$. Each
component of the integer triple $\mathbf p$ runs from $-p_{\max}$ to
$p_{\max}$, with $p_{\max}=2^{n_p-1}-1$, so the largest momentum along an axis
is $k_{\max}=2\pi p_{\max}/a$. The one-norm separates into the three terms of
the Hamiltonian,
\begin{equation}
  \lambda_T = \frac{6\eta\pi^2}{\Omega^{2/3}}\,2^{2n_p-2},\qquad
  \lambda_U = \frac{\eta\,\lambda_\zeta\,\lambda_\nu}{\pi\,\Omega^{1/3}},\qquad
  \lambda_V = \frac{\eta(\eta-1)\,\lambda_\nu}{2\pi\,\Omega^{1/3}},
  \label{eq:pwlambda}
\end{equation}
kinetic, electron--nucleus and electron--electron, where $\lambda_\zeta$ sums
the nuclear charges and $\lambda_\nu=\sum_{\boldsymbol\nu\neq0}|\boldsymbol\nu|^{-2}$
runs over the momentum transfers $\boldsymbol\nu$, the differences of two
momenta of the register. As the molecule is neutral, the electron
count enters as $\eta=\lambda_\zeta=219$, and the spin state does not enter
the first-quantized cost at all.

We take the Toffoli count and the one-norm from Ref.~\cite{Su2021} and the
logical qubit count from Ref.~\cite{Delgado2022}, see
Appendix~\ref{app:planewave} for the equations used and the remaining circuit
parameters, at the same $\Delta E = 1\,\mathrm{mHa}$ as every double-factorized
row of Table~\ref{tab:main}. We note that the qubitized walk operator requires the select operation
to be self-inverse, which the circuit of Ref.~\cite{Su2021} does not fully
ensure, so a corrected circuit may change the plane-wave counts slightly. We evaluate $\lambda_\nu$ exactly, because the
closed-form approximation in the resource estimator of PennyLane~\cite{pennylane}
is $29\%$ too low for the system here.

Two parameters have to be chosen for the plane-wave representation, the
register width $n_p$ and the box side $a$, and they are not independent,
because the plane-wave calculation has two errors that pull in opposite
directions. The resolution error comes from the finite cutoff $k_{\max}$, and
the periodic-image error from the interaction of the molecule with its copies
in the neighboring boxes. At fixed $n_p$, enlarging the box lowers every term of
Eq.~\eqref{eq:pwlambda} and the image error, but it also lowers $k_{\max}$, so
the resolution error rises. Keeping the resolution in a larger box therefore
takes more bits: since $k_{\max}=2\pi p_{\max}/a$, every doubling of the box at
fixed $k_{\max}$, and every doubling of $k_{\max}$ at fixed box, costs one
further bit per component. The one-norm barely changes when the box grows at
fixed $k_{\max}$, because every term of Eq.~\eqref{eq:pwlambda} is then
box-independent to leading order, and $\lambda$ stays within $1.4\%$. The cost of
a larger box appears instead in the Toffoli count of each walk step, which
grows with $n_p$.

\begin{figure}[t]\centering
\includegraphics[width=\textwidth]{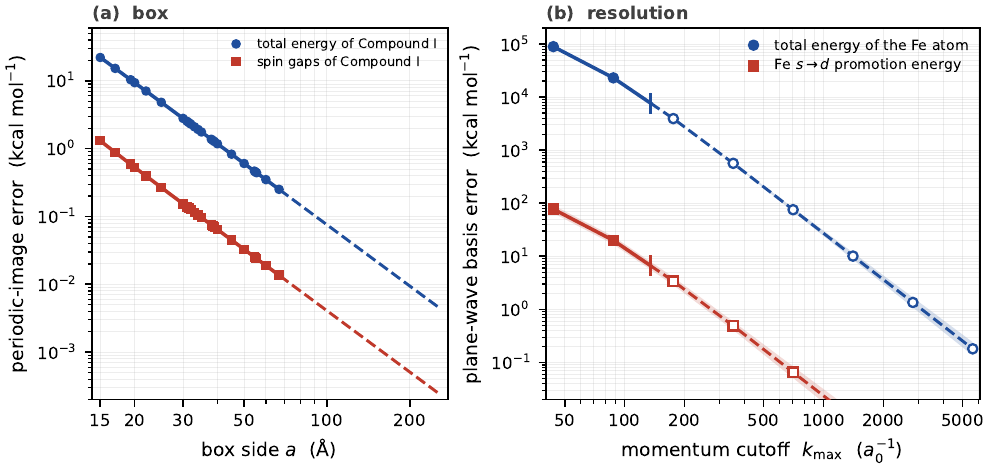}
\caption{The two error sources of the first-quantized plane-wave calculation.
(a) The periodic-image error of the total energy of Compound~I, for the
spin state where it is largest, and of the worst of its three spin gaps, against the
box side $a$, from the image model of Appendix~\ref{app:planewave}. (b) The plane-wave basis error of the free iron atom against
a cc-pwCV5Z~\cite{Balabanov2005} Hartree--Fock reference, for its total energy
and its $s\to d$ promotion energy, against the momentum cutoff $k_{\max}$. In (a) the markers are the boxes at which the image model is evaluated
directly. In (b) filled markers are computed cutoffs, open markers extrapolated
ones, and the vertical tick marks the largest computed cutoff. Curves are solid
where computed and dashed where extrapolated. The bands are explained in
Appendix~\ref{app:planewave}.}
\label{fig:matching}
\end{figure}

The periodic-image error falls as $1/a^3$ with the box side~\cite{Makov1995}.
We compute it with an image model and check the model against periodic
Hartree--Fock in cc-pVDZ. We give total energies in $\mathrm{mHa}$ and energy
differences between spin states in $\mathrm{kcal\,mol^{-1}}$. For boxes from $19.35$ to \SI{40}{\angstrom} the
image model reproduces periodic Hartree--Fock to within
$0.025\,\mathrm{kcal\,mol^{-1}}$ (Appendix~\ref{app:planewave},
Table~\ref{tab:imgdirect}). In a box of side \SI{20}{\angstrom}, about twice the
\SI{10}{\angstrom} extent of the molecule, the image error of the total
energy of Compound~I is $15\,\mathrm{mHa}$, and among its spin gaps it is
largest for the doublet--sextet gap, at $0.53\,\mathrm{kcal\,mol^{-1}}$
(Figure~\ref{fig:matching}a).

The resolution error, like the error of a Gaussian basis, comes from a finite
set of basis functions, but the two basis sets describe the atomic cores very
differently. A Gaussian basis is built from functions centered on the atoms and
fitted to atomic orbitals, so it describes each core with a few tight
functions. A plane wave has the same resolution everywhere in the box, and the
sharply peaked core orbitals need the highest momenta. In plane waves most of
the resolution error therefore sits in the atomic $1s$ cores, and in P450 it is
dominated by the $1s$ of iron, the atom with the highest nuclear charge in the
molecule.

A plane-wave Hartree--Fock calculation on the whole molecule at the required
resolution is out of reach, so we estimate the resolution error from
plane-wave calculations on small systems. For the total energy,
the error sits in the atomic cores and a core is local to its nucleus, so the
error of the total energy of Compound~I is the sum of the core errors of
its atoms at the same cutoff. We take the error of iron from the free iron
atom, that of sulfur from H$_2$S and those of oxygen, nitrogen, carbon and
hydrogen from their hydrides, all computed in small boxes, and sum them over
the 43 atoms, see Appendix~\ref{app:planewave}. Iron contributes about $90\%$
of the sum, and its term is shown in Figure~\ref{fig:matching}b.

For the spin gaps this approach does not work, because the cores are the same in every
spin state and their error cancels in a gap. What remains comes from the
small differences between the states close to the nuclei, and above all close
to the iron nucleus. Since plane waves fail at the nucleus, the resolution
error of a state grows with the electron density there. To leading order it is
proportional to that density. The constant of proportionality,
$\kappa(k_{\max})$, is the energy the plane-wave basis misses per unit of
electron density at the nucleus, because it cannot resolve the cusp of the
wavefunction there. It falls as the cutoff $k_{\max}$ grows, and it depends on
the nuclear charge, which sets how sharp the cusp is, but not on the chemical
environment, which barely changes the wavefunction that close to the nucleus.
The error of a gap is then $\kappa(k_{\max})$ times the change of the density
at the iron nucleus between the two states. We give every density change relative
to the density at that nucleus, so $\kappa$ is an energy.

We obtain $\kappa(k_{\max})$ from the $s\to d$ promotion energy of the free
iron atom, which moves both $4s$ electrons into a $3d$ orbital, from the
closed-shell configuration $3d^6 4s^2$ to $3d^8$. Plane waves have no $s$ or
$d$ functions, so we fix the two configurations by the symmetry of the occupied
orbitals around the atom, see Appendix~\ref{app:planewave}. A $3d$ orbital has
no density at the nucleus, so the promotion lowers the density there by a
known amount, the contribution of the two $4s$ electrons, $7.3\times10^{-4}$ of
the total. We compute the promotion energy in plane-wave Hartree--Fock up to
$k_{\max}=135\,a_0^{-1}$, with $a_0$ the Bohr radius, which is affordable because $k_{\max}$ grows as the
box shrinks, and an iron atom fits in a box with a side of a few
\si{\angstrom}. Its error at each cutoff, divided by the known density change,
gives $\kappa(k_{\max})$. From restricted open-shell Hartree--Fock (ROHF)
calculations on the full Compound~I in cc-pVQZ we obtain the densities of the
sextet, quartet and doublet. Between two of these states the density at the
iron nucleus changes by $5$ to $13\%$ of the change the promotion makes, and
$\kappa(k_{\max})$ times that change gives the resolution error of each gap.
The sulfur $1s$ core enters the same way, with $\kappa$ rescaled to the nuclear
charge of sulfur, see Appendix~\ref{app:planewave}. The cores of the lighter
atoms are not included.

With both errors computed, we can now match the plane-wave and the Gaussian calculations.
An exact comparison would need a correlated calculation on Compound~I in plane
waves at the resolution in question, which cannot be run classically. We
therefore match on the two Hartree--Fock quantities whose plane-wave errors we
have just estimated, the total energy of Compound~I and its spin gaps. The spin
gaps are also the quantity whose resolution motivates the quantum calculation
of Ref.~\cite{Goings2022}. The reference for both representations
is the complete-basis-set Hartree--Fock limit, which we extrapolate from
cc-pVDZ, cc-pVTZ and cc-pVQZ with a three-point exponential.

For the total energy we use the sextet ground state. Its ROHF energy lies
$372$, $102$ and $28\,\mathrm{mHa}$ above the complete-basis-set limit in
cc-pVDZ, cc-pVTZ and cc-pVQZ. We take these errors as the accuracy each
Gaussian basis delivers on the total energy, so a plane-wave calculation
matches a basis when its own total-energy error is no larger. For the spin
gaps we compute the three ROHF gaps among the sextet, quartet and doublet in
each Gaussian basis, listed in Table~\ref{tab:gaps}. At the Hartree--Fock limit
the quartet and the doublet lie $35.1$ and $38.8\,\mathrm{kcal\,mol^{-1}}$ above
the sextet. These gaps are not a prediction of the spin ordering of
Compound~I. Only the basis-set error of each gap enters the matching, measured
on the same Hartree--Fock states in both representations, so the comparison
does not depend on which state lies lowest. We take the largest error of the
three gaps as the accuracy the basis delivers, $2.57$, $0.58$ and
$0.13\,\mathrm{kcal\,mol^{-1}}$ for cc-pVDZ, cc-pVTZ and cc-pVQZ. For both the
total energy and the spin gaps, we then look for the combination of momentum
register and box with the lowest Toffoli count at which the sum of the image
and the resolution error stays within the accuracy of that Gaussian basis.

\begin{table}[t]\centering
\caption{Double factorization in the full Gaussian space and first
quantization in plane waves matched to its accuracy, on the Hartree--Fock total
energy and on the Hartree--Fock spin gaps of Compound~I. For plane waves,
$n_p$ is the momentum register and $a$ the box side. All counts are
at the default circuit-synthesis precisions.}
\label{tab:compare}
\footnotesize
\setlength{\tabcolsep}{2.5pt}
\begin{tabular}{lrrlrrlrr}
\toprule
 & \multicolumn{2}{c}{double factorization} & \multicolumn{3}{c}{plane waves, total energy} & \multicolumn{3}{c}{plane waves, spin gaps}\\
\cmidrule(lr){2-3}\cmidrule(lr){4-6}\cmidrule(lr){7-9}
Level ($N$) & Toffoli & qubits & $n_p$, $a$ & Toffoli & qubits & $n_p$, $a$ & Toffoli & qubits\\
\midrule
cc-pVDZ (500) & $5.7\times10^{13}$ & \num{81203} & $13$, \SI{28}{\angstrom} & $1.0\times10^{16}$ & \num{12174} & $11$, \SI{35.5}{\angstrom} & $8.8\times10^{14}$ & \num{10157}\\
cc-pVTZ (1092) & $1.05\times10^{15}$ & \num{351843} & $14$, \SI{35.5}{\angstrom} & $2.3\times10^{16}$ & \num{13108} & $12$, \SI{39}{\angstrom} & $2.1\times10^{15}$ & \num{11126}\\
cc-pVQZ (2043) & $1.13\times10^{16}$ & \num{1311833} & $15$, \SI{45}{\angstrom} & $5.5\times10^{16}$ & \num{14119} & $14$, \SI{93}{\angstrom} & $5.1\times10^{15}$ & \num{13037}\\
\bottomrule
\end{tabular}
\end{table}

Table~\ref{tab:compare} lists the matched estimates. From cc-pVDZ to cc-pVQZ
the double-factorization Toffoli count grows by a factor of $200$, while the
plane-wave count grows by a factor of $5$ on the total energy and $6$ on the
spin gaps. Each step along the basis-set series improves the Gaussian accuracy
about fourfold. Plane waves reach the same gain with one or two more bits per
momentum component, which raises their Toffoli count by a factor of two to
three. The Gaussian basis needs about twice the orbitals for it, which raises
the double-factorization count by an order of magnitude. The plane-wave count
therefore approaches the Gaussian one along the series. On the total energy the
plane-wave count stays above the Gaussian count at every level. On the spin gaps
it falls below the Gaussian count at cc-pVQZ accuracy, by a factor of $2.2$. This last match rests on the extrapolation of
the calibration: every match except the cc-pVDZ spin-gap match needs a larger cutoff
than those at which the core errors are computed, $135\,a_0^{-1}$ for iron:
up to $290\,a_0^{-1}$ on the spin gaps and $1210\,a_0^{-1}$ on the total
energy. It also rests on the matching rule.
Matching each gap against its own Gaussian error instead of the largest one
gives a plane-wave count $1.1$ times the Gaussian one at cc-pVQZ accuracy,
see Appendix~\ref{app:planewave}.

The logical qubit counts differ far more than the Toffoli counts. Plane waves
need about $10^4$ logical qubits at every level, whereas the Gaussian circuit grows
from $8\times10^4$ at cc-pVDZ to $1.3\times10^6$ at cc-pVQZ, or
$6.6\times10^5$ for $0.22\%$ more Toffoli gates. Trading gates for
qubits brings the Gaussian circuit down to $4.5\times10^4$ qubits at cc-pVQZ, at ten
times its Toffoli count, see Appendix~\ref{app:precision}. This trade lowers the
space-time volume, the product of logical qubits and Toffoli gates. Plane waves have the smaller volume on the
spin gaps from cc-pVTZ accuracy on, by a factor of $8$ at cc-pVTZ and $74$ at
cc-pVQZ, and on the total energy at cc-pVQZ accuracy, by a factor of $6$,
although their Toffoli count stays higher there.

\section{Conclusions}
Using double factorization, we have estimated the cost of the complete orbital
spaces of two canonical benchmark systems, P450 Compound~I in cc-pVDZ, cc-pVTZ
and cc-pVQZ (500, 1092 and 2043 orbitals) and FeMoco in def2-SVP and def2-TZVP
(641 and 1151 orbitals), and of a series of P450 models that grows from 43 to
221 atoms in cc-pVDZ (500 to 2159 orbitals) resembling the atomic environment of the catalytic centre of a P450 isoform.

Run through our pipeline, the
published 58-orbital P450 model reproduces its published one-norm and Toffoli
count. For the Reiher 54-orbital FeMoco Hamiltonian we reproduce the one-norms
of Refs.~\cite{vonBurg2021,Lee2021} at their own thresholds, except the value
Ref.~\cite{vonBurg2021} gives at $1\,\mathrm{mHa}$, see
Appendix~\ref{app:validation}. These comparisons check our implementation against
the published ones.

To the best of our knowledge these are the first directly computed estimates for
the complete Gaussian orbital spaces of transition-metal molecules of this size.
These numbers tell us what a composite scheme that recovers the dynamic
correlation is allowed to cost. Such a scheme puts only the strongly correlated
active space on the quantum computer and recovers the remaining dynamic
correlation some other way, by a classical perturbative correction of the CASPT2
or NEVPT2 type or by downfolding it into the encoded Hamiltonian. It is worth
its extra computational cost only if that cost is lower than the direct cost
reported here. That budget is wide: the full cc-pVDZ space of P450 needs
$5.7\times10^{13}$ Toffoli gates, what some $3\times10^{3}$ runs of the published
58-orbital circuit would cost, cc-pVTZ $6\times10^{4}$ of them and cc-pVQZ
$6\times10^{5}$.

The numbers also fix the exchange rates between accuracy and cost, which is what
a resource estimate quoted at a single point cannot do. Along the basis-set series the cost grows as $\lambda\propto N^{2.3}$ and
$\mathrm{Toffoli}\propto N^{3.8}$.
Along the model series at fixed basis it grows as $N^{1.8}$ and $N^{3.3}$ respectively.
An extrapolation of the published active-space costings underestimates the
full-space cost several times over, so the full-space cost has to be computed
rather than extrapolated.

We also find that within double
factorization the conventional first factorization is not the cheapest: the
Cholesky vectors, which the pipeline computes anyway, lower the one-norm by a factor of
$1.99$ to $2.99$ across the five full spaces, at the price of a one-norm that is
no longer a canonical property of the Hamiltonian.

In plane waves we estimate the cost of the same P450 model in first
quantization, at the register and box our matching procedure selects for each
Gaussian basis. Matched in this way on the Hartree--Fock total energy and on the
Hartree--Fock spin gaps of Compound~I, the first-quantized plane-wave Toffoli
count approaches the Gaussian one as the basis grows, because a
Gaussian basis adds resolution with orbitals and plane waves add it with bits,
so each step along the basis-set series costs double factorization far more than
it costs plane waves. On the total energy plane waves stay more expensive at
every level, and on the spin gaps they fall below double factorization at
cc-pVQZ accuracy. Plane waves need about $10^4$ logical qubits at every
level, against $1.3\times10^6$ for the Gaussian circuit at cc-pVQZ, so at
cc-pVQZ accuracy their space-time volume is the smaller one on both observables. Both calculations are all-electron with bare
Coulomb nuclei, which is the harder setting for plane waves. Non-local
pseudopotentials, which the first-quantized algorithm now
supports~\cite{Berry2024}, would bring the plane-wave numbers down, at the
price of one more approximation.

Several directions follow. First, the accuracy criterion rests on MP2 in the full spaces, a weak probe for these systems, because CCSD(T) is out of reach at the full-space sizes. Second, the
plane-wave matching is at the Hartree--Fock level, on ROHF stand-ins for the
spin states, with the plane-wave error transferred from atomic calibrations,
beyond the cutoffs at which they were computed in five of the six matches.
Correlated energies converge more slowly in a Gaussian basis than Hartree--Fock
energies, so a matching on correlated quantities is the test of where the two
costs meet. First quantization in an arbitrary basis~\cite{Georges2025} is the
natural third comparison, because it runs in the same Gaussian bases as double
factorization and so needs no matching at all. Third, on the Gaussian side we cost double factorization only. Tensor
hypercontraction~\cite{Lee2021} is the cheaper representation at active-space
sizes, and the symmetry shifts of the BLISS family~\cite{Loaiza2023} compose with it. A THC or BLISS-THC treatment~\cite{Caesura2025,Deka2024} of a full orbital space would bring these
estimates down, and we have not attempted one: $\lambda$-regularized THC fitting
is not established at $N>1000$. Spectrum amplification~\cite{Low2025} lowers
the cost of every factorization that writes the two-body term as a sum of
squares, double factorization and THC among them. We make no claim that double factorization is the cheapest Gaussian-basis
representation at this scale, nor that the plane-wave algorithm costed here is
the cheapest first-quantized one, only that these are the two whose full-space
cost can now be computed. Both estimates follow published cost models of complete algorithms, so neither rests on an asymptotic scaling argument.
Finally, the initial-state overlap remains uncosted here, and has been analyzed
elsewhere~\cite{Tubman2018,LeeNat2023,Fomichev2024}. The repetition count it
implies is not included in any figure we report.

\section*{Computational details}

Integrals and molecular orbitals were obtained with PySCF~\cite{pyscf}, and
costs with the \texttt{resource\_\allowbreak estimates} module of
OpenFermion~\cite{openfermion}, which
implements the cost model of Ref.~\cite{Lee2021}. The periodic calculations of
Table~\ref{tab:imgdirect} were run with the periodic module of PySCF. The
closed-form $\lambda_\nu$ we compare against in Section~\ref{sec:planewave} is that of PennyLane~\cite{pennylane}.

\section*{Acknowledgments}
We thank Clemens Utschig-Utschig, Cris Cortes, Philipp Ernst and Mark Steudtner for discussions and for comments on the
manuscript.

\bibliographystyle{unsrt}
\bibliography{refs}

\appendix
\clearpage
\phantomsection
\section*{Appendix}
\section{The pipeline and its validation}
\label{app:validation}

The pipeline has five steps: (i) matrix-free pivoted
Cholesky over atomic-orbital integrals, (ii) rotation of the factors to the
molecular-orbital basis, (iii) the first factorization on the Gram or the Cholesky route,
(iv) second factorization and truncation, and (v) the cost model.

We check steps (iii)--(v) against two published active spaces, taking each
Hamiltonian as it is distributed. The integrals of the 58-orbital space X of
Ref.~\cite{Goings2022} are available on Zenodo~\cite{Goings2022data}.
Applying the Gram route to them reproduces the reference implementation
exactly in $L$, $\Xi$ and $\lambda$ at every threshold, and in the Toffoli
count to the two significant figures Ref.~\cite{Goings2022} gives. The
54-orbital FeMoco Hamiltonian of Ref.~\cite{Reiher2017} is the one
distributed with Ref.~\cite{openfermion}. Applying the Gram route to it gives
$\lambda = 296.910\,\mathrm{Ha}$ untruncated. Refs.~\cite{vonBurg2021,Lee2021}
publish one-norms for that Hamiltonian, each at its own threshold, so there
we compare row by row rather than against the untruncated limit. The
$296.9\,\mathrm{Ha}$ of
Ref.~\cite{vonBurg2021} is their optimistic
$\varepsilon_{\mathrm{in}}=73\,\mathrm{mHa}$ entry, and at the
$1\,\mathrm{mHa}$ that reference itself adopts the value is
$300.5\,\mathrm{Ha}$, which lies above our untruncated value and which we do
not reproduce. The $296.8\,\mathrm{Ha}$ of Ref.~\cite{Lee2021} is
their $5\times10^{-5}$ row, where we give $296.823\,\mathrm{Ha}$.
The one-body contribution
$\lambda_1 = 38.574\,\mathrm{Ha}$ and the gauge-invariant
$\operatorname{tr}M$ are bit-identical between the two routes, the gauge
reaching only the two-body term.

Steps (i) and (ii) cannot be checked against a published active space. We
check them directly at full scale instead. At $N=500$ the restricted
open-shell Hartree--Fock energy rebuilt from the factors is
$-2756.49261118\,\mathrm{Ha}$, against the $-2756.49261146\,\mathrm{Ha}$ of
the converged self-consistent-field calculation the orbitals come from, a
difference of $2.8\times10^{-7}\,\mathrm{Ha}$ which tests the decomposition,
the transformation and the orbital coefficients at once.

The pivoted Cholesky returns $R$ vectors. Along the basis-set series, at the
43-atom molecule, $R$ is \num{7101}, \num{12579} and \num{22584} in cc-pVDZ,
cc-pVTZ and cc-pVQZ. Along the
model series, all in cc-pVDZ, it rises from \num{12032} for M81 to \num{31208} for M221, a flat
$14.1N$ to $14.5N$ along the model series. The rank therefore grows linearly in $N$ rather
than quadratically, which is what makes the Gram route of
Section~\ref{sec:method} affordable at these sizes.

Those decompositions did not all reach the nominal
$\tau_{\mathrm{CD}}=10^{-8}$. The
largest residual diagonal at termination is $9.90\times10^{-9}$ at cc-pVDZ and
below $10^{-8}$ for every model from M81 to M221, but
$6.4\times10^{-8}$ at cc-pVTZ and $2.2\times10^{-8}$ at cc-pVQZ, because both
of those decompositions were stopped before reaching the criterion. Those two values are recovered from the factors on disk, by forming
the exact atomic-orbital diagonal and subtracting what the retained vectors
capture. They are the thresholds the reported numbers correspond to, so the
two larger bases carry looser Cholesky representations than the
rest.

The threshold $\tau_{\mathrm{CD}}$ applies to the residual diagonal in the
atomic-orbital basis, whereas the circuit sees the orthonormal
molecular-orbital basis. The two bases are related by the molecular-orbital
coefficients $C$, with $CC^{\top}=S^{-1}$ for the atomic-orbital overlap
matrix $S$, so residual components along eigenvectors of $S$ with small
eigenvalues are amplified in the molecular-orbital basis. The smallest
eigenvalue of $S$ falls from $2.1\times10^{-4}$ at cc-pVDZ to
$3.5\times10^{-6}$ at cc-pVQZ. The trace of the residual supermatrix in the
molecular-orbital basis, which a single exchange-matrix build gives, still
stays between $1.9\times10^{-5}$ and $1.2\times10^{-4}$ of
$\operatorname{tr}M$ across the three bases.

A direct test confirms that the residual does not limit the reported numbers.
Repeating the cc-pVDZ decomposition at $\tau_{\mathrm{CD}}=10^{-10}$ instead
of $10^{-8}$ grows the rank by $46\%$, from \num{7101} to \num{10338}, while
the extra vectors lie in directions the first \num{7101} already span to
within $10^{-8}$, so $L$ is unchanged at \num{3318} and
$\lambda^{\mathrm{Gram}}$ moves by $7\times10^{-6}$ relative. The Cholesky
route is more sensitive to the same change: $L$ moves from \num{4409} to
\num{4428}, $\Xi$ from \num{419710} to \num{430916} and
$\lambda^{\mathrm{Chol}}$ by $2.4\times10^{-3}$ relative, some $340$ times the
Gram-route shift. The Gram route uses the Cholesky vectors only through the
span they define, which converges quickly, while the Cholesky route uses the
vectors themselves and inherits the pivot ordering at the new threshold. That
sensitivity does not affect the comparisons made here, which are all at a
common $\tau_{\mathrm{CD}}$. Because the amplification grows with basis
quality, the threshold should be monitored in the molecular-orbital basis
beyond cc-pVQZ or with diffuse functions.


\subsection{Truncation thresholds}\label{app:thresholds}

Table~\ref{tab:tofferr} gives the full $\tau_{\mathrm{DF}}$ sweep behind the
convergence statement of Section~\ref{sec:results} and behind the full-space
Toffoli counts at the calibrated thresholds of Section~\ref{sec:gauge}. On the full cc-pVDZ space of P450 it also lets us compare the Gram and
the Cholesky route at equal truncation error, by which we mean an equal
supermatrix reconstruction error $\|M-M_{\mathrm t}\|_F$, the one measure of
truncation defined on both routes. We sweep each route over
$\tau_{\mathrm{DF}}$ from $10^{-1}$ to $10^{-4}$, using the points of
Table~\ref{tab:tofferr} down to $10^{-4}$ and one further point at
$\tau_{\mathrm{DF}}=10^{-1}$ not listed there, and read
its Toffoli count at each target error, interpolating the Toffoli count
against the reconstruction error on log--log axes between the two sweep points
that bracket the target. Every target falls between two sweep points on both
routes. Across the six targets $1.0$, $0.5$, $0.2$, $0.1$, $0.05$ and
$0.02\,\mathrm{Ha}$ the Gram route costs $3.14$, $3.77$, $4.43$, $4.88$, $5.30$
and $5.78\times10^{13}$ Toffoli gates and the Cholesky route $0.99$, $1.19$,
$1.51$, $1.76$, $1.99$ and $2.31\times10^{13}$, ratios of $3.17$, $3.17$,
$2.93$, $2.77$, $2.66$ and $2.50$.

The MP2 and CCSD(T) comparisons take orbitals, Fock matrices and denominators
from the exact integrals and truncate only the two-electron integrals entering
the correlation energy. The MP2 energies are evaluated on semicanonical
orbitals, that is on orbitals obtained by diagonalizing the $\alpha$ and
$\beta$ Fock matrices separately within the occupied and virtual blocks, which
an open-shell reference requires because restricted open-shell orbitals
diagonalize neither the $\alpha$ nor the $\beta$ Fock matrix. They therefore measure what $\tau_{\mathrm{DF}}$ does to
correlation at a fixed reference, and say nothing about the one-body matrix
$T$: the circuit encodes $T$ as built from the untruncated factors and holds it
fixed as $\tau_{\mathrm{DF}}$ is switched on, so these checks bound no error in
the mean-field part of the encoded operator.

We evaluate the criterion for P450 in cc-pVDZ only, because the untruncated
factors it compares against occupy \SI{60}{\giga\byte} at cc-pVTZ and
\SI{377}{\giga\byte} at cc-pVQZ. The two larger P450 bases, the model series
from M81 to M221 and both FeMoco bases carry the same $\tau_{\mathrm{DF}}=10^{-3}$ without it having been tested there,
so for them convergence means that the threshold was carried over from cc-pVDZ
rather than checked.

The target itself, $\Delta E = 1\,\mathrm{mHa}$, is the convention of the
active-space literature. The basis-set error of a cc-pVDZ correlation energy
for a 43-atom iron complex is larger by two orders of magnitude, so every
double-factorization cost in this paper is the cost of resolving a stated
model Hamiltonian, and only
error cancellation in a relative energy makes that target chemically
meaningful.

\begin{table}[h]\centering
\caption{The $\tau_{\mathrm{DF}}$ sweep on the full cc-pVDZ space of P450, on
the Gram route and on the Cholesky route: the one-norm, the Toffoli count and
the MP2 error at each threshold. $L$ is the
first-factorization (outer) rank and $\Xi$ the number of retained
second-factorization eigenvectors. The MP2 error is measured against that
route's own untruncated factors. Monotonicity in $\tau_{\mathrm{DF}}$ is not
guaranteed on either route.}
\label{tab:tofferr}
\footnotesize
\begin{tabular}{lrrrrrr}
\toprule
Route & $\tau_{\mathrm{DF}}$ & $L$ & $\Xi$ & $\lambda$ ($\mathrm{Ha}$) & Toffoli & MP2 error (m$\mathrm{Ha}$)\\
\midrule
Gram     & $3\times10^{-2}$ & \num{1756} & \num{446154} & \num{64019} & $3.5\times10^{13}$ & $+2.502$\\
         & $1\times10^{-2}$ & \num{2340} & \num{698985} & \num{65651} & $4.3\times10^{13}$ & $+1.622$\\
         & $3\times10^{-3}$ & \num{2915} & \num{965259} & \num{66226} & $5.0\times10^{13}$ & $+0.376$\\
         & $1\times10^{-3}$ & \num{3318} & \num{1195451} & \num{66390} & $5.7\times10^{13}$ & $+0.175$\\
         & $3\times10^{-4}$ & \num{3777} & \num{1431902} & \num{66444} & $6.1\times10^{13}$ & $+0.114$\\
         & $1\times10^{-4}$ & \num{4205} & \num{1657693} & \num{66460} & $6.4\times10^{13}$ & $+0.041$\\
         & $3\times10^{-5}$ & \num{4740} & \num{1925492} & \num{66466} & $6.8\times10^{13}$ & $+0.010$\\
\midrule
Cholesky & $3\times10^{-2}$ & \num{2054} & \num{72901} & \num{32628} & $9.0\times10^{12}$ & $+0.814$\\
         & $1\times10^{-2}$ & \num{2686} & \num{135134} & \num{33029} & $1.1\times10^{13}$ & $-0.103$\\
         & $3\times10^{-3}$ & \num{3713} & \num{252039} & \num{33286} & $1.4\times10^{13}$ & $+0.262$\\
         & $1\times10^{-3}$ & \num{4409} & \num{419710} & \num{33409} & $1.8\times10^{13}$ & $-0.017$\\
         & $3\times10^{-4}$ & \num{5061} & \num{674017} & \num{33473} & $2.1\times10^{13}$ & $-0.010$\\
         & $1\times10^{-4}$ & \num{5921} & \num{957405} & \num{33496} & $2.5\times10^{13}$ & $<0.001$\\
         & $3\times10^{-5}$ & \num{6679} & \num{1295022} & \num{33505} & $3.0\times10^{13}$ & $+0.001$\\
\bottomrule
\end{tabular}
\end{table}

\section{Cross-validation against an independent implementation}
\label{app:crossval}

Appendix~\ref{app:validation} checks the pipeline step by step. Here we check
it end to end, by running our route and the standard route on the same
Hamiltonian. That is possible only on small molecules, where both routes are
affordable.

Table~\ref{tab:crossval} reports twenty combinations of system and basis:
sixteen main-group molecules in cc-pVDZ, one of which is water, and water
again in four further basis sets. The reference
implementation of Ref.~\cite{openfermion} eigendecomposes the dense
molecular-orbital tensor. Our pipeline takes the atomic-orbital integrals and
forms neither the tensor nor the supermatrix. We run each system at
$\tau_{\mathrm{DF}}=10^{-2}$, $10^{-3}$, $10^{-4}$ and $10^{-5}$, giving
$80$ comparisons.

Of these, $51$ give Toffoli counts exactly the same to the
last bit, and none differs by more than $4.9\times10^{-3}$ relative.
Tightening the threshold to $\tau_{\mathrm{CD}}=10^{-12}$ brings eighteen of
the twenty systems to between $3\times10^{-16}$ and $2\times10^{-9}$ relative
in the one-norm. The remaining two are CH$_4$ and CH$_3$. For these two
systems, tightening $\tau_{\mathrm{CD}}$ from $10^{-8}$ to $10^{-12}$ moves
the disagreement in $\lambda$ only from $4.0\times10^{-4}$ to
$2.2\times10^{-4}$ and from $1.6\times10^{-3}$ to $6.8\times10^{-4}$ relative,
less than a factor of three.

\begin{table}[htbp]\centering
\caption{Our pipeline against the dense molecular-orbital implementation of
Ref.~\cite{openfermion}, to test whether starting from the atomic-orbital
integrals changes any costed quantity. $\Delta L$ and $\Delta\Xi$ are the
largest discrepancies over four thresholds, $\Delta\lambda$ the largest
relative discrepancy in the one-norm, and $\Delta T$ the largest relative
discrepancy in the Toffoli count. Tightening $\tau_{\mathrm{CD}}$ closes the gap everywhere
except CH$_4$ and CH$_3$, where it comes from degenerate blocks. The CH$_4$ of
this table is built from a z-matrix that rounds the tetrahedral angle to
$109.471^\circ$, which lowers its symmetry to $D_{2d}$ and splits its threefold
blocks, so it is not the exactly tetrahedral CH$_4$ of Table~\ref{tab:routes}
and its gap is smaller.}
\label{tab:crossval}
\footnotesize
\begin{tabular}{lrrrrrr}
\toprule
 & & & & \multicolumn{2}{c}{$\Delta\lambda$, relative} & \\
\cmidrule(lr){5-6}
System & $N$ & $\Delta L$ & $\Delta\Xi$
 & $\tau_{\mathrm{CD}}{=}10^{-8}$ & $10^{-12}$ & $\Delta T$\\
\midrule
\multicolumn{7}{l}{cc-pVDZ}\\
LiH & $19$ & $0$ & $0$ & $2.4\times 10^{-8}$ & $8.4\times 10^{-15}$ & $0$ \\
HF & $19$ & $0$ & $0$ & $4.1\times 10^{-10}$ & $4.8\times 10^{-16}$ & $0$ \\
H$_2$O & $24$ & $0$ & $0$ & $1.2\times 10^{-8}$ & $1.5\times 10^{-14}$ & $0$ \\
BeH$_2$ & $24$ & $0$ & $4$ & $3.4\times 10^{-8}$ & $5.2\times 10^{-14}$ & $5.8\times 10^{-4}$ \\
N$_2$ & $28$ & $0$ & $0$ & $1.2\times 10^{-7}$ & $5.4\times 10^{-11}$ & $0$ \\
CO & $28$ & $0$ & $0$ & $5.9\times 10^{-8}$ & $2.6\times 10^{-13}$ & $0$ \\
NH$_3$ & $29$ & $0$ & $2$ & $8.9\times 10^{-8}$ & $4.4\times 10^{-14}$ & $7.8\times 10^{-5}$ \\
CH$_4$ & $34$ & $9$ & $54$ & $4.0\times 10^{-4}$ & $2.2\times 10^{-4}$ & $4.9\times 10^{-3}$ \\
H$_2$CO & $38$ & $0$ & $1$ & $1.7\times 10^{-7}$ & $8.6\times 10^{-13}$ & $9.7\times 10^{-7}$ \\
H$_2$O$_2$ & $38$ & $0$ & $5$ & $7.0\times 10^{-8}$ & $1.4\times 10^{-12}$ & $1.6\times 10^{-4}$ \\
C$_2$H$_2$ & $38$ & $0$ & $12$ & $4.3\times 10^{-6}$ & $5.4\times 10^{-10}$ & $5.1\times 10^{-4}$ \\
C$_2$H$_4$ & $48$ & $0$ & $2$ & $6.7\times 10^{-7}$ & $5.1\times 10^{-12}$ & $6.5\times 10^{-7}$ \\
OH & $19$ & $0$ & $0$ & $9.8\times 10^{-10}$ & $2.1\times 10^{-15}$ & $0$ \\
NO & $28$ & $0$ & $2$ & $2.0\times 10^{-7}$ & $5.9\times 10^{-13}$ & $2.8\times 10^{-4}$ \\
O$_2$ & $28$ & $0$ & $0$ & $2.4\times 10^{-8}$ & $1.2\times 10^{-13}$ & $0$ \\
CH$_3$ & $29$ & $0$ & $14$ & $1.6\times 10^{-3}$ & $6.8\times 10^{-4}$ & $2.3\times 10^{-3}$ \\
\midrule
\multicolumn{7}{l}{H$_2$O, basis sequence}\\
6-31G & $13$ & $0$ & $1$ & $4.5\times 10^{-8}$ & $2.5\times 10^{-15}$ & $2.4\times 10^{-4}$ \\
def2-SVP & $24$ & $0$ & $1$ & $9.1\times 10^{-9}$ & $3.4\times 10^{-16}$ & $0$ \\
aug-cc-pVDZ & $41$ & $1$ & $15$ & $2.1\times 10^{-6}$ & $1.6\times 10^{-9}$ & $1.7\times 10^{-3}$ \\
cc-pVTZ & $58$ & $1$ & $29$ & $3.7\times 10^{-6}$ & $8.2\times 10^{-10}$ & $5.2\times 10^{-4}$ \\
\bottomrule\end{tabular}
\end{table}

The reason is that both molecules carry degenerate blocks in the spectrum of
the supermatrix. The eigenvectors spanning such a block are fixed only up to
an orthogonal rotation within it, while $\lambda$ depends on the individual
factors and not on the spectrum alone. Mixing each degenerate block of the
exact eigendecomposition by a random orthogonal matrix leaves the Hamiltonian
untouched, the integrals and eigenvalues reproduced to $10^{-14}$, but moves
$\lambda_2$ by $1.0\times10^{-3}$ relative for CH$_4$ and $2.5\times10^{-3}$
for CH$_3$. In a linear molecule the same test leaves $\lambda_2$ unchanged to
machine precision, because the molecule's own symmetry supplies every rotation
within each two-dimensional block, so the mixing is a symmetry operation and
cannot change the eigenvalues of any factor. For a discrete point group such
as the $D_{2d}$ of this CH$_4$ or the $D_{3h}$ of CH$_3$ a random rotation is almost never a symmetry operation.
Published one-norms of such symmetric systems therefore carry an
implementation-dependent component, and the rows marked $\dagger$ of
Table~\ref{tab:routes} carry the same ambiguity. Neither
system reported in this paper is affected, because neither geometry carries
the spatial symmetry that would force a degenerate block. The ambiguity is a
property of the eigendecomposition, and the Cholesky route never forms one: at
a fixed pivoting convention and $\tau_{\mathrm{CD}}$ its one-norm is
reproducible on every system of Table~\ref{tab:routes}, the nine marked
$\dagger$ included.

We also run both factorizations of Section~\ref{sec:gauge} on these twenty
systems and on twenty more, among them anions and cations, transition-metal
hydrides and oxides, FeCl$_2$, CF$_4$, the water trimer and benzene
(Table~\ref{tab:routes}). The Cholesky one-norm is lower on every one, by
factors of $1.05$ to $1.49$, with the Toffoli ratio tracking it. Within this
set the advantage grows with the size of the molecule rather than with the
number of functions on it, and the whole range sits below the $1.99$ to $2.29$
of Table~\ref{tab:gauge} for P450.

\begin{table}[htbp]\centering
\caption{Both factorizations against the dense molecular-orbital
implementation of Ref.~\cite{openfermion}, to compare the Gram and the
Cholesky one-norm against a common benchmark. All rows are at
$\tau_{\mathrm{DF}}=10^{-5}$, one-norms in $\mathrm{Ha}$, basis cc-pVDZ unless
stated. The $\tau_{\mathrm{CD}}$ column gives the negative exponent of the
Cholesky threshold. Rows marked $\dagger$ are those whose Gram one-norm the
convention does not fix, because the molecule's symmetry leaves a degenerate
block free to rotate, which explains the differences in one-norm between
the reference and the Gram route in those rows, up to $1.9\%$ for SiH$_4$.}
\label{tab:routes}
\scriptsize
\begin{tabular}{lrrrrrrr}
\toprule
 & & & \multicolumn{3}{c}{$\lambda$ ($\mathrm{Ha}$)} & &\\
\cmidrule(lr){4-6}
System & $N$ & $\tau_{\mathrm{CD}}$ & Ref.~\cite{openfermion} & Gram & Cholesky
 & $\lambda^{\mathrm{Gram}}/\lambda^{\mathrm{Chol}}$ & Toffoli ratio\\
\midrule
H$_2$O, 6-31G & $13$ & $8$ & 73.1 & 73.1 & 62.2 & $1.18$ & $1.19$ \\
F$^-$$^{\dagger}$ & $14$ & $11$ & 149.8 & 149.7 & 142.4 & $1.05$ & $1.05$ \\
Ne$^{\dagger}$ & $14$ & $11$ & 167.0 & 166.9 & 158.7 & $1.05$ & $1.06$ \\
HF & $19$ & $8$ & 235.1 & 235.1 & 216.8 & $1.08$ & $1.07$ \\
LiH & $19$ & $8$ & 104.9 & 104.9 & 97.1 & $1.08$ & $1.07$ \\
OH & $19$ & $8$ & 217.1 & 217.1 & 199.8 & $1.09$ & $1.07$ \\
OH$^-$ & $19$ & $11$ & 217.3 & 217.3 & 200.0 & $1.09$ & $1.07$ \\
BeH$_2$ & $24$ & $8$ & 219.2 & 219.2 & 200.8 & $1.09$ & $1.05$ \\
H$_2$O & $24$ & $8$ & 328.2 & 328.2 & 290.6 & $1.13$ & $1.12$ \\
H$_2$O, def2-SVP & $24$ & $8$ & 331.1 & 331.1 & 289.4 & $1.14$ & $1.15$ \\
CN$^-$ & $28$ & $11$ & 361.2 & 361.2 & 310.9 & $1.16$ & $1.10$ \\
CO & $28$ & $8$ & 377.9 & 377.9 & 328.6 & $1.15$ & $1.10$ \\
N$_2$ & $28$ & $8$ & 392.1 & 392.1 & 333.9 & $1.17$ & $1.12$ \\
NO & $28$ & $8$ & 408.3 & 408.3 & 344.7 & $1.18$ & $1.12$ \\
O$_2$ & $28$ & $8$ & 433.4 & 433.4 & 356.1 & $1.22$ & $1.17$ \\
CH$_3$$^{\dagger}$ & $29$ & $8$ & 400.0 & 399.4 & 351.2 & $1.14$ & $1.14$ \\
H$_3$O$^+$$^{\dagger}$ & $29$ & $11$ & 455.8 & 456.0 & 393.1 & $1.16$ & $1.15$ \\
NH$_3$ & $29$ & $8$ & 434.0 & 434.0 & 376.2 & $1.15$ & $1.11$ \\
OH$^-$, aug-cc-pVDZ & $32$ & $11$ & 474.0 & 474.0 & 428.4 & $1.11$ & $1.07$ \\
CH$_4$$^{\dagger}$ & $34$ & $11$ & 543.6 & 540.0 & 470.8 & $1.15$ & $1.10$ \\
NH$_4^+$$^{\dagger}$ & $34$ & $11$ & 580.3 & 574.2 & 496.7 & $1.16$ & $1.11$ \\
CrH, def2-SVP & $36$ & $11$ & 842.4 & 842.4 & 736.8 & $1.14$ & $1.11$ \\
CuH, def2-SVP & $36$ & $11$ & \num{1164.0} & \num{1164.0} & \num{1035.0} & $1.12$ & $1.10$ \\
MnH, def2-SVP & $36$ & $11$ & 910.0 & 910.0 & 795.3 & $1.14$ & $1.13$ \\
ScH, def2-SVP & $36$ & $11$ & 675.8 & 675.8 & 578.9 & $1.17$ & $1.15$ \\
C$_2$H$_2$ & $38$ & $8$ & 612.1 & 612.1 & 507.1 & $1.21$ & $1.16$ \\
H$_2$CO & $38$ & $8$ & 661.7 & 661.7 & 541.7 & $1.22$ & $1.21$ \\
H$_2$O$_2$ & $38$ & $8$ & 739.7 & 739.7 & 565.0 & $1.31$ & $1.34$ \\
SiH$_4$$^{\dagger}$ & $38$ & $11$ & 566.1 & 576.7 & 464.0 & $1.24$ & $1.21$ \\
H$_2$O, aug-cc-pVDZ & $41$ & $8$ & 740.7 & 740.7 & 647.1 & $1.14$ & $1.13$ \\
FeO, def2-SVP & $45$ & $11$ & \num{1255.5} & \num{1255.5} & \num{1018.9} & $1.23$ & $1.21$ \\
NiO, def2-SVP & $45$ & $11$ & \num{1380.6} & \num{1380.6} & \num{1139.6} & $1.21$ & $1.20$ \\
TiO, def2-SVP & $45$ & $11$ & \num{1036.7} & \num{1036.7} & 818.1 & $1.27$ & $1.24$ \\
VO, def2-SVP & $45$ & $11$ & \num{1098.5} & \num{1098.5} & 873.2 & $1.26$ & $1.22$ \\
C$_2$H$_4$ & $48$ & $8$ & 973.7 & 973.7 & 769.5 & $1.27$ & $1.24$ \\
H$_2$O, cc-pVTZ & $58$ & $8$ & \num{2468.8} & \num{2468.8} & \num{2168.4} & $1.14$ & $1.10$ \\
FeCl$_2$, def2-SVP & $67$ & $11$ & \num{2152.3} & \num{2152.3} & \num{1519.6} & $1.42$ & $1.40$ \\
CF$_4$$^{\dagger}$ & $70$ & $11$ & \num{2084.9} & \num{2077.1} & \num{1406.1} & $1.48$ & $1.52$ \\
(H$_2$O)$_3$ & $72$ & $11$ & \num{2159.2} & \num{2159.2} & \num{1453.8} & $1.49$ & $1.63$ \\
C$_6$H$_6$$^{\dagger}$ & $114$ & $11$ & \num{4569.0} & \num{4572.4} & \num{3060.3} & $1.49$ & $1.50$ \\
\bottomrule
\end{tabular}
\end{table}

\section{The orbital-count series}\label{app:nested}

This appendix gives in full the nested series whose conclusion
Section~\ref{sec:results} states: how the spaces were built, the costings they
carry, and the behavior of $\lambda_1$ that breaks the power law.

\begin{figure}[t]\centering
\includegraphics[width=\textwidth]{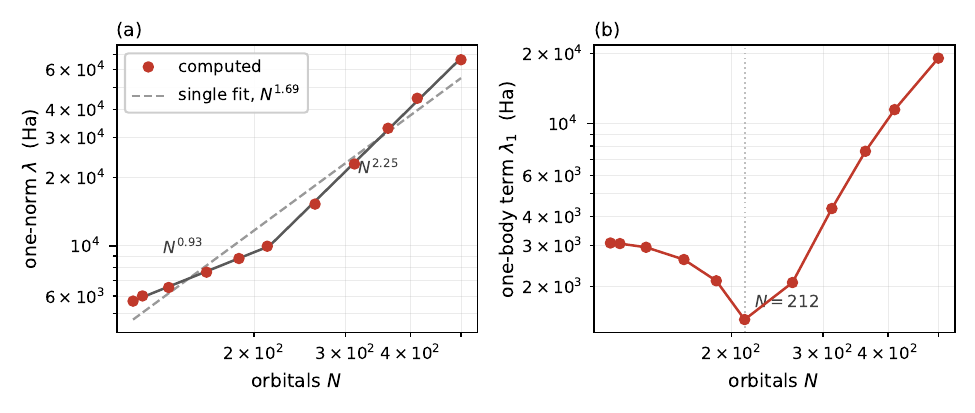}
\caption{Costings of nested subspaces of the cc-pVDZ space of P450, Gram route
at $\tau_{\mathrm{DF}}=10^{-3}$, with the virtuals ordered by MP2
natural-orbital occupation and truncated at successively looser occupations.
(a) The one-norm against the orbital count, with power-law fits. (b) The
one-body term $\lambda_1$ against the orbital count.}
\label{fig:nested}
\end{figure}

Starting from the $N=500$ cc-pVDZ molecular orbitals, the occupied and singly
occupied ones are retained and the virtuals are ordered by their MP2
natural-orbital occupation. Truncating at successively looser occupations gives
orbital spaces that are each contained in the next, and the factorization is
rerun in each.
Figure~\ref{fig:nested} plots the eleven costings against the orbital count
they reach.

Of the two fits of Section~\ref{sec:results}, the one over $N=212$--$500$
lies close to the basis-set exponents. A fit over all eleven points returns
$\lambda\propto N^{1.69}$, which describes neither branch. The break sits near $N\approx212$.

What changes at that point is the one-body term, which is not monotone in $N$.
It falls from $\num{3068}\,\mathrm{Ha}$ at $N=117$ to $\num{1439}\,\mathrm{Ha}$ at
$N=212$ and then rises to $\num{19074}\,\mathrm{Ha}$ at $N=500$, its share of $\lambda$ tracing the same path from
$54\%$ down to $14\%$ and back to $29\%$. The Coulomb term of Eq.~\eqref{eq:lambda} runs over every orbital in the
space, so each virtual added screens a little more of the nuclear attraction in
the one-body integrals and $\lambda_1$ falls. Past $N\approx212$ the
eigenvalues the added orbitals themselves contribute outweigh
that cancellation and it climbs again. Since $\lambda_2$ grows throughout, the
total is monotone and the non-monotonicity is visible only when the two are
separated.

The shallow branch should not be read as physics. The spaces from $N=117$ to
$N=212$ are aggressive truncations rather than converged models: the space at
$N=117$ drops every virtual with an MP2 natural-orbital occupation below
$5.8\times10^{-2}$, three orders of magnitude above the smallest occupation in
the full space, $5.5\times10^{-5}$. What the series establishes is that no single exponent in $N$
describes the cost, not what either exponent is.

\section{The P450 models}\label{app:systems}

The model series is built from
the crystal structure of human CYP3A4, PDB
entry~1TQN~\cite{Yano2004}, by retaining every residue which has a heavy atom
within \SI{6.03}{\angstrom} of the iron, which admits seven residues alongside
the heme and the distal water (HOH509) converted to the ferryl oxo. Selection at the
residue level means the only bonds broken are peptide C--N bonds, each capped with a neutral acetyl or N-methylamide group built from the
crystallographic coordinates of the residue removed rather than from idealized
ones. The model systems are accordingly protonated, with both heme propionates in their neutral form. Other crystal waters apart from HOH509 are removed. The resulting model, M221, is neutral at $2S=5$ and optimized with UB3LYP~\cite{Becke1993,LeeYangParr1988}, cc-pVDZ on the light atoms and LANL2DZ~\cite{Hay1985}
with its effective core potential on iron, the 48 cap atoms held fixed.

The
models down to M81 remove one residue at a time in order of decreasing distance from the iron. M81 is the heme with its substituents and a methylthiolate ligand
($N=852$), restoring the full Cys442 gives M98, and Ala305, Thr309, Ile443, Gly444, Met445 and Phe435 enter in turn to give M120, M146, M165, M172, M189 and M221, the last at
$N=2159$. Below M81 the model series leaves the protein and trims the cofactor: M43
removes both propionates, the four methyl groups and the two vinyl groups,
leaving the unsubstituted porphine core with the ferryl oxo and the
methylthiolate ligand ($N=500$). Every heavy atom inherits its coordinates from the M221 minimum and only the cap hydrogens that a given truncation creates
are relaxed, the largest displacement anywhere in the series being
\SI{0.091}{\angstrom}, so the iron first shell is numerically identical at all
nine levels. The model series
therefore isolates the cost of adding protein environment at a fixed active
site. For the model series we skip the self-consistent field and write the
Hamiltonian in L\"owdin-orthogonalized atomic orbitals. On a 43-atom model these
give the same $L$, $\Xi$, Toffoli count and qubit count as restricted
open-shell orbitals, and a one-norm that agrees to a relative
$3\times10^{-12}$.

The basis-set series keeps the 43-atom model at the
geometry of Ref.~\cite{Goings2022}, which is what makes it comparable with the
published active space. The smallest member of the model series, M43, is the same molecule at the protein geometry, so the two series share no common geometry. The heavy atoms of M43 and of the published geometry differ by a root-mean-square deviation of \SI{0.11}{\angstrom} after superposition, and that is why the two 500-orbital rows of
Table~\ref{tab:main} are not identical: the one-norm $\lambda$ differs by
$376\,\mathrm{Ha}$, or $0.6\%$.

\section{FeMoco}\label{app:femoco}
FeMoco is the 39-atom cluster model C$_7$H$_9$Fe$_7$MoN$_2$O$_3$S$_{10}$ of
Ref.~\cite{Reiher2017}, in its structure~1 and at the charge $+3$ that
reference assigns to it. Ref.~\cite{Reiher2017} treats that structure at
$S=0$, while cautioning that its own spin and charge states need not match the
resting state of nitrogenase. We take the high-spin $2S=34$ state instead, to
obtain an orthonormal orbital basis and not as a claim about the ground
state. We take the geometry of structure~1 from Table~VIII of
Ref.~\cite{Reiher2017}, the structure the published 54-orbital active space was
built from, and use def2-SVP and def2-TZVP on all atoms ($N=641$ and
$N=1151$). The def2 sets place the Stuttgart--Dresden effective core potential
on Mo~\cite{Andrae1990}, which also supplies its scalar-relativistic treatment,
exactly as in Ref.~\cite{Reiher2017}: the electron count is $473$ nuclear
charges, less the $28$ electrons that potential replaces, less the cluster
charge, giving $442$. The orbitals come from restricted open-shell
Hartree--Fock with density fitting, converged to $10^{-8}\,\mathrm{Ha}$ in the
energy, with no point-group symmetry and no atomic orbitals removed for linear
dependence, exactly as for our own P450 orbitals in cc-pVTZ and cc-pVQZ.
Table~\ref{tab:femoco} reports the costs on both routes. The Cholesky rank is
\num{8860} and \num{14158} in the two bases, at an achieved
$\tau_{\mathrm{CD}}$ of $9.97\times10^{-9}$ in both. Of the quantities behind
the gauge gap of Section~\ref{sec:gauge}, all untruncated: the one-body one-norm
$\lambda_1$, which both routes share, is \num{16379} and
$\num{98947}\,\mathrm{Ha}$. The Gram-route $\lambda_2$ is
\num{83236} and $\num{296100}\,\mathrm{Ha}$, for a total of \num{99614} and
$\num{395048}\,\mathrm{Ha}$. The two routes stand at
$\lambda^{\mathrm{Gram}}/\lambda^{\mathrm{Chol}} = 2.985$ and $2.608$, with
$\lambda_2^{\mathrm{Gram}}/\lambda_2^{\mathrm{Chol}} = 4.900$ and $5.635$.
The total ratio falls with orbital count while the $\lambda_2$ ratio rises,
because the one-body term, the same on both routes, grows from $16\%$ to $25\%$
of the Gram one-norm.

\begin{table}[htbp]\centering
\caption{FeMoco on both routes. The shaded row is the published 54-orbital
active space of Ref.~\cite{Reiher2017}, run through our pipeline. The two
unshaded rows are the full orbital spaces computed here, at
$\tau_{\mathrm{DF}}=10^{-3}$. $L$ and the logical qubit count are the Gram
route's. The shaded row is not on a common footing with the full-space rows: it
is pivoted in the Pipek--Mezey localized orbitals the distributed Hamiltonian
carries, the full spaces in atomic orbitals.}
\label{tab:femoco}
\footnotesize
\setlength{\tabcolsep}{3.5pt}
\begin{tabular}{lrrrrrrrr}
\toprule
 & & \multicolumn{2}{c}{$\lambda$ ($\mathrm{Ha}$)} & \multicolumn{2}{c}{Toffoli} & \multicolumn{2}{c}{$\Xi$} & \\
\cmidrule(lr){3-4}\cmidrule(lr){5-6}\cmidrule(lr){7-8}
Space & $L$ & Gram & Cholesky & Gram & Cholesky & Gram & Cholesky & qubits\\
\midrule
\rowcolor{priorwork} 54, Reiher model~\cite{Reiher2017} & \num{384} & $295.2$ & $185.4$ & $1.2\times10^{10}$ & $7.1\times10^{9}$ & \num{14062} & \num{12293} & \num{4593}\\
641 (def2-SVP) & \num{4081} & \num{99498} & \num{33253} & $1.18\times10^{14}$ & $2.15\times10^{13}$ & \num{1908463} & \num{461651} & \num{206610}\\
1151 (def2-TZVP) & \num{7703} & \num{394673} & \num{151076} & $1.08\times10^{15}$ & $2.20\times10^{14}$ & \num{6420814} & \num{1590007} & \num{370841}\\
\bottomrule
\end{tabular}
\end{table}

\section{The momentum-register series in full}\label{app:planewave}

Table~\ref{tab:planewave} reports the first-quantized plane-wave cost of the
43-atom model for a range of momentum registers $n_p$, in a box of side
\SI{20}{\angstrom}, at $\eta=\lambda_\zeta=219$ and $b_r=7$. In this appendix
we use this box as a reference box: a register of $n_p$ bits in a box of side
$a$ reaches the same largest momentum $k_{\max}$ as a register of
$n_{\mathrm{eff}} = n_p-\log_2(a/\SI{20}{\angstrom})$ bits in the
\SI{20}{\angstrom} box, so that one unit of $n_{\mathrm{eff}}$ is a doubling of
$k_{\max}$. We
take the Toffoli count per walk step and the one-norm from Eqs.~(125) and
(126) of Ref.~\cite{Su2021} and the logical qubit count from Eq.~(101) of
Ref.~\cite{Delgado2022}. The step count uses
$\Delta E\,(1-9\alpha^2)^{1/2}$ in place of $\Delta E$, with $\alpha=0.01$ the
error fraction Eq.~(131) of Ref.~\cite{Su2021} gives each of the other
approximations, which raises it by $0.05\%$. We use the cubic momentum set. The spherical set
would lower $\lambda_\nu$ by $18\%$, since it drops the high-$|\nu|$ corners of
the cube, but it needs an arithmetic test inside the walk step.

We evaluate the momentum-transfer sum
$\lambda_\nu=\sum_{\boldsymbol\nu\neq0}|\boldsymbol\nu|^{-2}$ exactly, with
every component of $\boldsymbol\nu$ running from $-m$ to $m$ and
$m=2p_{\max}$, by summing each line of fixed $(\nu_y,\nu_z)$ in closed form
through the digamma and trigamma functions, so the calculation scales as $m^2$
rather than $m^3$. Direct summation and an independent theta-function
representation reproduce the result to $2.4\times10^{-16}$ and
$5.6\times10^{-11}$ relative over the registers each can reach.

The rotations that prepare the equal superpositions of the state preparation
are carried to $b_r=7$ bits, the value of Ref.~\cite{Su2021}. Fewer bits lower
the success probability of that preparation and raise $\lambda$, more add
Toffoli gates to every walk step, and the total stays within $0.1\%$ of its best
value for $b_r$ between $6$ and $10$.

\begin{table}[htbp]\centering
\caption{Cost of the first-quantized circuit for P450 Compound~I as the
number of bits $n_p$ in the momentum register is increased at a fixed box: $\eta=219$ electrons in a
$(\SI{20}{\angstrom})^3$ box of volume $\Omega=\num{53987}\,a_0^3$, cubic
momentum set, $\Delta E = 1\,\mathrm{mHa}$. Here $p_{\max}$ is the largest
momentum index per Cartesian component, and $\lambda_T$, $\lambda_U$ and
$\lambda_V$ are the kinetic, electron--nucleus and electron--electron
contributions of Eq.~\eqref{eq:pwlambda}, assembled into the
$\lambda$ column by Eq.~(126) of Ref.~\cite{Su2021}, which adds the
amplitude-amplification and inequality-test factors. The number of walk steps
is $\lceil\pi\lambda/(2\Delta E)\rceil$. The rows matched to the Gaussian bases sit in larger boxes and are given in
Table~\ref{tab:compare}.}
\label{tab:planewave}
\footnotesize
\setlength{\tabcolsep}{3pt}
\begin{tabular}{lrrrrrrr}
\toprule
 & $n_p=10$ & $n_p=11$ & $n_p=12$ & $n_p=13$ & $n_p=14$ & $n_p=15$ & $n_p=16$\\
\midrule
$p_{\max}$ & \num{511} & \num{1023} & \num{2047} & \num{4095} & \num{8191} & \num{16383} & \num{32767}\\
$k_{\max}$ ($a_0^{-1}$) & $85.0$ & $170.1$ & $340.3$ & $680.8$ & $1361.7$ & $2723.6$ & $5447.4$\\
plane waves $(2^{n_p}-1)^3$ & $1.07\times10^{9}$ & $8.58\times10^{9}$ & $6.87\times10^{10}$ & $5.50\times10^{11}$ & $4.40\times10^{12}$ & $3.52\times10^{13}$ & $2.81\times10^{14}$\\
$\lambda_\nu$ & \num{15685} & \num{31401} & \num{62834} & \num{125701} & \num{251434} & \num{502899} & \num{1005831}\\
\midrule
$\lambda_T$ ($\mathrm{Ha}$) & $2.38\times10^{6}$ & $9.52\times10^{6}$ & $3.81\times10^{7}$ & $1.52\times10^{8}$ & $6.09\times10^{8}$ & $2.44\times10^{9}$ & $9.75\times10^{9}$\\
$\lambda_U$ ($\mathrm{Ha}$) & $6.34\times10^{6}$ & $1.27\times10^{7}$ & $2.54\times10^{7}$ & $5.08\times10^{7}$ & $1.02\times10^{8}$ & $2.03\times10^{8}$ & $4.06\times10^{8}$\\
$\lambda_V$ ($\mathrm{Ha}$) & $3.15\times10^{6}$ & $6.31\times10^{6}$ & $1.26\times10^{7}$ & $2.53\times10^{7}$ & $5.05\times10^{7}$ & $1.01\times10^{8}$ & $2.02\times10^{8}$\\
$\lambda$ ($\mathrm{Ha}$) & $1.19\times10^{7}$ & $2.86\times10^{7}$ & $7.62\times10^{7}$ & $2.29\times10^{8}$ & $7.62\times10^{8}$ & $2.74\times10^{9}$ & $1.04\times10^{10}$\\
\midrule
Toffoli per walk step & \num{37010} & \num{40978} & \num{45010} & \num{49110} & \num{53274} & \num{57506} & \num{61804}\\
walk steps & $1.87\times10^{10}$ & $4.49\times10^{10}$ & $1.20\times10^{11}$ & $3.59\times10^{11}$ & $1.20\times10^{12}$ & $4.31\times10^{12}$ & $1.63\times10^{13}$\\
Toffoli & $6.91\times10^{14}$ & $1.84\times10^{15}$ & $5.39\times10^{15}$ & $1.76\times10^{16}$ & $6.38\times10^{16}$ & $2.48\times10^{17}$ & $1.01\times10^{18}$\\
logical qubits & \num{9255} & \num{10214} & \num{11187} & \num{12176} & \num{13179} & \num{14194} & \num{15225}\\
\bottomrule
\end{tabular}
\end{table}

Table~\ref{tab:planewave} holds the box fixed at the \SI{20}{\angstrom}
reference and increases only the number of bits in the momentum register. Two
errors act in opposite directions: the resolution error falls as bits are
added at a fixed box, while the periodic-image error falls as the box grows,
which at a fixed resolution costs further bits. The optimization behind
Section~\ref{sec:planewave} therefore runs over both parameters at once, on
registers from $n_p=11$ and boxes from \SI{15}{\angstrom} upward in steps of
\SI{0.5}{\angstrom}. Every match, including the variants behind the ranges in
brackets, lands at $n_p\leq16$, where $\lambda_\nu$ is computed exactly. The Gaussian errors come from the ROHF sextet, quartet and doublet in
cc-pVDZ, cc-pVTZ and cc-pVQZ at the sextet geometry of
Ref.~\cite{Goings2022}. The quartet and the doublet are the lowest ROHF
solutions we obtain by starting the self-consistent field from the sextet
orbitals in cc-pVDZ and converging at the target spin. As reference we use the Hartree--Fock limit $E_\infty$ of each
state, from a three-point exponential in the cardinal number
$X$ of the basis (Table~\ref{tab:gaps}).

We obtain the plane-wave basis error of a gap in three steps. We read the
calibration of Figure~\ref{fig:matching}, the error of the iron $s\to d$
promotion energy, at the $n_{\mathrm{eff}}$ of the register and box. The
matching reads the calibration tabulated at whole numbers of bits, so at
a fractional $n_{\mathrm{eff}}$ we interpolate the logarithm of the error
linearly between the two neighboring registers. Following the model of
Section~\ref{sec:planewave}, the error of a gap is then $\kappa(k_{\max})$
times the relative density change at the iron nucleus between its two states,
with $\kappa(k_{\max})$ the promotion-energy error divided by the promotion's
own change, $7.3\times10^{-4}$.
Table~\ref{tab:gaps} lists that fraction for every gap and basis.

In plane waves an orbital is not labeled $s$ or $d$, but an orbital of an atom
at the center of the box still has the symmetry of an $s$ or a $d$ orbital. We
therefore fix each configuration of the iron atom by prescribing how many
occupied orbitals have each symmetry, so the self-consistent field cannot move
from one configuration to the other.

We compute the iron calibration in small boxes at continuous $k_{\max}$, as
plotted in Figure~\ref{fig:matching}(b). The three calibration boxes, of $2.12$, $2.65$ and
\SI{3.70}{\angstrom}, give fitted error prefactors that agree to $19\%$ once
each is rescaled by the density change at the nucleus in its box, and the two
widest agree to $0.8\%$, which tests the density-change scaling. The band on
the promotion energy in Figure~\ref{fig:matching}(b) spans these three boxes
together with a variant that scales by the density change of the free atom
instead.

The sulfur $1s$ core adds a smaller error of the same kind, which we also take
from the iron calibration. The core error of an atom of nuclear charge $Z$
depends on the cutoff only through $k_{\max}/Z$, with an amplitude that grows
as $Z^{2.11}$, and the core errors of C, N, O, S and Fe fall on this one curve
to within $1$ to $4\%$ at $k_{\max}/Z$ from $2$ to $5$. The sulfur error at a
cutoff $k_{\max}$ is therefore the iron error at the higher cutoff
$26k_{\max}/16$, multiplied by $(16/26)^{2.11}$ and by the relative density
change at the sulfur nucleus. The same collapse onto $k_{\max}/Z$ is what
extends the iron calibration beyond the cutoffs at which it was computed. As an
alternative we extrapolate the iron data alone, and these two are the
extrapolations of the calibration referred to below. Their spread is the band
on the total energy in Figure~\ref{fig:matching}(b), which closes where the
curve is computed.

For the total energy of Compound~I we sum the core errors of the atoms of the
43-atom model, one iron, one sulfur, one oxygen, four nitrogen, $21$ carbon and
$15$ hydrogen atoms. A core error is local to its nucleus and depends on
$k_{\max}$ but not on the box or the bonding, so each atom's error can be
computed in a small box. We take the hydrogen error as half the error of H$_2$,
and the carbon, nitrogen and oxygen errors from CH$_4$, NH$_3$ and H$_2$O less
their hydrogen part, all in a box of side \SI{5.3}{\angstrom} at $22$ cutoffs from $2.5$
to $94\,a_0^{-1}$. The sulfur error comes from H$_2$S less its hydrogen part, in
boxes of $5.3$ and \SI{3.7}{\angstrom} up to $77\,a_0^{-1}$, and the iron error from the free
atom as above. Each error is taken against the Hartree--Fock limit of the same
molecule in the same box. Beyond its largest computed cutoff, each element is
continued as $k_{\max}^{-3}$, the decay of the energy a $1s$ cusp leaves beyond
the cutoff, and, as a bound, with its local exponent at the largest computed
cutoff, $2.80$ for the light atoms and $2.48$ for sulfur. These calibrations
use the spherical momentum set, which at equal $k_{\max}$ holds fewer plane
waves than the cubic set we estimate the cost of, so they overestimate the error
of the cube. At the matched registers iron contributes $86$ to $90\%$ of the sum,
and sulfur most of the rest.

On the spin gaps the matched box grows as the accuracy tightens, from
\SI{35.5}{\angstrom} at cc-pVDZ to \SI{93}{\angstrom} at cc-pVQZ, because the
image error falls only as $1/a^3$, while a larger box at fixed resolution adds
only the $\log_2(a/\SI{20}{\angstrom})$ bits per component that keep $k_{\max}$ fixed.
On the total energy the resolution error dominates and the boxes stay between
$28$ and \SI{45}{\angstrom}. The matches sit at $n_{\mathrm{eff}}$ of
$10.17$, $11.04$ and $11.78$ on the spin gaps and $12.51$, $13.17$ and $13.83$
on the total energy. The calibrations are computed up to $n_{\mathrm{eff}}=10.67$
for iron and $9.9$ to $10.1$ for the lighter atoms, so every match except the
cc-pVDZ spin-gap match relies on extrapolating the core errors, by up to $1.1$
bits on the spin gaps and $3.2$ bits on the total energy.

The ranges in brackets in Table~\ref{tab:metrics} repeat the matching for
every combination of the uncertain inputs: the lower edge, center and upper
edge of the promotion-energy band, the two extrapolations of the calibration
beyond the computed cutoffs, four image models, namely the computed one, half
and twice of it and one with the leading term subtracted, and, for the spin
gaps, the density changes from cc-pVDZ, cc-pVTZ and cc-pVQZ. That gives $72$
combinations for the spin-gap rows and $24$ for the others. The range is the lowest and highest Toffoli ratio
among them, not a confidence interval.

The image error of each gap comes from a classical model rather than from
periodic calculations. For each spin state we take the converged ROHF/cc-pVDZ
density of the isolated molecule, fit it to an auxiliary basis, and compute
the electrostatic energy of that fixed charge distribution with its periodic
copies in a cubic box, as a sum over reciprocal lattice vectors that contains
all orders in $1/a$. To it we add the leading exchange-hole term. One
molecular calculation per state therefore serves every box. The number of
reciprocal lattice vectors in the sum grows as $a^3$, so we evaluate the model
at $24$ boxes from $15$ to \SI{67}{\angstrom} and above \SI{67}{\angstrom}
use the exact leading term $-2\pi D^2/3a^3$, with $D^2$ the squared dipole
moment of the state plus the spread of its exchange hole, plus a
$c_5/a^5+c_7/a^7$ fitted for $a\geq\SI{22}{\angstrom}$, which reproduces
every computed box from the reference box upward to
$1.4\times10^{-4}\,\mathrm{kcal\,mol^{-1}}$, far below any matched error.

The box search evaluates the image error from that model at every box on its
grid, out to \SI{250}{\angstrom}, where a direct periodic calculation is
affordable at only a handful. We therefore measure the image error directly at
five boxes, to test the model the search relies on everywhere else. For boxes
of $19.35$, $20$, $25$, $30$ and \SI{40}{\angstrom} we run restricted
open-shell Hartree--Fock on Compound~I repeated on a cubic lattice of that
side. We sample only the $\Gamma$ point, the center of the Brillouin zone,
which suffices for a single molecule in a large cell because the cell holds
the molecule and vacuum and its bands are flat. We use the same cc-pVDZ basis,
density-fitted in def2-universal-jkfit~\cite{Weigend2008}, with the Ewald treatment of the
exchange divergence and an integral precision of $10^{-8}$, and subtract the
free-space energy of the same state from the same code with the same fitting.
All fifteen periodic calculations converge.
Both sides of the comparison remove the same constant. The Ewald treatment of
the exchange divergence supplies each electron's interaction with its own
periodic images and the compensating background, $\eta\xi/2a$ with
$\xi=2.8373$ the simple-cubic Madelung constant and $a$ in bohr, which is
worth $8.50$ down to $4.11\,\mathrm{Ha}$ across these boxes. The image model
removes it by construction, and the first-quantized Hamiltonian of
Ref.~\cite{Su2021} never carries it, the $i\neq j$ restriction of its
electron--electron term excluding the self-image. That constant depends on the
cell and the electron count alone, so it is the same for all three spin states
and cancels from every gap exactly.
Table~\ref{tab:imgdirect} sets the state-dependent remainder beside the
model, at each of the five boxes run directly. On the gaps the two agree to $0.025$, $0.021$, $0.007$,
$0.003$ and $0.0008\,\mathrm{kcal\,mol^{-1}}$ across those five boxes. On the
total energy of a single state, where the image error is $16$ to $67$
times larger than in any gap, they agree to $0.6$, $0.6$, $0.3$, $0.2$ and
$0.1\%$. The model is the smaller of the two on the gaps that involve the
sextet, by at most $8.1\%$ of the value it predicts, and the larger by at most
$0.9\%$ on the doublet--quartet gap, so the shortfall sits well inside the
doubled-image variant within the ranges of Table~\ref{tab:metrics}. Between $25$
and \SI{40}{\angstrom} the measured gaps fall as $a^{-2.8}$, $a^{-3.1}$ and
$a^{-3.7}$, the $1/a^3$ of the leading term with higher-order corrections,
which is the decay the model assumes above its computed boxes. Of the three
spin-gap boxes of Table~\ref{tab:compare}, \SI{35.5}{\angstrom} and
\SI{39}{\angstrom} lie inside the measured range. At the third,
\SI{93}{\angstrom}, the model gives $0.005\,\mathrm{kcal\,mol^{-1}}$ on the
worst gap, and extrapolating the measured points gives the same.

\begin{table}[htbp]\centering
\caption{The periodic-image error of Compound~I's spin gaps measured directly,
against the image model that enters the box search. Direct is restricted
open-shell Hartree--Fock in cc-pVDZ at the $\Gamma$ point of a cubic box of side
$a$ minus the same calculation on the isolated molecule, in the same basis and
with the same density fitting. Model is the quantity described above, read at
its own computed boxes. Gaps are labeled by the spin multiplicities of the two
states, as in Table~\ref{tab:gaps}, and every gap entry is in
$\mathrm{kcal\,mol^{-1}}$. The last pair of columns is the image error of the
sextet total energy, in $\mathrm{mHa}$.
Each gap entry is a difference of two such numbers, converted to
$\mathrm{kcal\,mol^{-1}}$.}
\label{tab:imgdirect}
\footnotesize
\setlength{\tabcolsep}{4pt}
\begin{tabular}{lrrrrrrrr}
\toprule
 & \multicolumn{2}{c}{4--6} & \multicolumn{2}{c}{2--6} & \multicolumn{2}{c}{2--4} & \multicolumn{2}{c}{sextet total (mHa)}\\
\cmidrule(lr){2-3}\cmidrule(lr){4-5}\cmidrule(lr){6-7}\cmidrule(lr){8-9}
$a$ (\AA) & model & direct & model & direct & model & direct & model & direct\\
\midrule
$19.35$ & $-0.3047$ & $-0.3295$ & $-0.5884$ & $-0.6108$ & $-0.2837$ & $-0.2812$ & $-15.60$ & $-15.69$\\
$20$ & $-0.2850$ & $-0.3061$ & $-0.5311$ & $-0.5504$ & $-0.2462$ & $-0.2443$ & $-14.14$ & $-14.22$\\
$25$ & $-0.1696$ & $-0.1767$ & $-0.2677$ & $-0.2744$ & $-0.0980$ & $-0.0977$ & $-7.262$ & $-7.286$\\
$30$ & $-0.1055$ & $-0.1084$ & $-0.1536$ & $-0.1564$ & $-0.0482$ & $-0.0481$ & $-4.209$ & $-4.218$\\
$40$ & $-0.0475$ & $-0.0483$ & $-0.0643$ & $-0.0650$ & $-0.0168$ & $-0.0167$ & $-1.778$ & $-1.780$\\
\bottomrule
\end{tabular}
\end{table}

On the basis error alone, the iron promotion energy places cc-pVDZ at
$n_{\mathrm{eff}} = 11.1$ to $11.3$, cc-pVTZ at $11.8$ to $12.0$ and cc-pVQZ at $13.0$ to
$13.2$. Matching gap by gap, with the image error added and the box free, the
doublet--quartet gap sets the match at cc-pVDZ and cc-pVTZ and the
doublet--sextet gap at cc-pVQZ. Against the same $n_{\mathrm{eff}}$ in the
reference box the matched rows have one-norms within $1.4\%$ and Toffoli counts
$6\%$, $5\%$ and $28\%$ higher, because a larger box needs more bits to reach
the same cutoff. Table~\ref{tab:metrics} gives the comparison on the
other quantities we matched on.

\begin{table}[htbp]\centering
\caption{The Gaussian side of the matching: the error target each plane-wave
match has to stay within, and the density changes that scale the calibration to
each gap. Upper block: the three ROHF spin gaps of Compound~I in each basis
and their Hartree--Fock limit, all in $\mathrm{kcal\,mol^{-1}}$, from the
three-point exponential. The error of a basis on a gap is its entry less the limit. Lower
block: the
relative change of the density at the iron nucleus between the two states of
each gap as a fraction of its change in the free-atom $s\to d$ promotion,
$7.3\times10^{-4}$, and the relative change at the sulfur nucleus, in cc-pVDZ,
cc-pVTZ and cc-pVQZ. The iron entries are given relative to the promotion
because $\kappa$ is calibrated on it, while the sulfur entries enter with
$\kappa$ rescaled to sulfur and so are given as they are. Gaps are labeled by
the spin multiplicities of the two states.}
\label{tab:gaps}
\footnotesize
\setlength{\tabcolsep}{3pt}
\begin{tabular}{lrrrrrr}
\toprule
Gap & cc-pVDZ & cc-pVTZ & cc-pVQZ & \multicolumn{3}{c}{Hartree--Fock limit}\\
\midrule
4--6 & $32.523$ & $34.509$ & $34.964$ & \multicolumn{3}{c}{$35.091$}\\
2--6 & $36.527$ & $38.495$ & $38.818$ & \multicolumn{3}{c}{$38.829$}\\
2--4 & $4.004$ & $3.987$ & $3.854$ & \multicolumn{3}{c}{$3.738$}\\
\midrule
 & \multicolumn{3}{c}{iron, fraction of the promotion} & \multicolumn{3}{c}{sulfur}\\
\cmidrule(lr){2-4}\cmidrule(lr){5-7}
4--6 & $0.128$ & $0.136$ & $0.131$ & $1.8\times10^{-4}$ & $1.7\times10^{-4}$ & $1.5\times10^{-4}$\\
2--6 & $0.068$ & $0.059$ & $0.052$ & $1.8\times10^{-6}$ & $1.0\times10^{-6}$ & $4.8\times10^{-7}$\\
2--4 & $0.060$ & $0.076$ & $0.080$ & $1.8\times10^{-4}$ & $1.7\times10^{-4}$ & $1.5\times10^{-4}$\\
\bottomrule
\end{tabular}
\end{table}

\begin{table}[htbp]\centering
\caption{How the comparison depends on the quantity matched: the Toffoli ratio
of plane waves over double factorization (Table~\ref{tab:main}, default
precision) on every quantity we matched on, as a central value and, in brackets,
the range over the band edges, the two extrapolations of the calibration,
four image models and, in the spin-gap rows, the density changes of the three
bases, with the box chosen anew for every entry. The first spin-gap row is that of Table~\ref{tab:compare}, matched on the
worst of the three gaps. The second matches each gap against that basis's own
error on it. The iron promotion energy is the calibrant of Figure~\ref{fig:matching}b,
matched on its own Gaussian errors with the Compound~I image error added. The
total-energy row matches the core error summed over the atoms of Compound~I,
together with the total-energy image error.}
\label{tab:metrics}
\footnotesize
\setlength{\tabcolsep}{4pt}
\begin{tabular}{lrrr}
\toprule
Matched quantity & cc-pVDZ & cc-pVTZ & cc-pVQZ\\
\midrule
Compound~I spin gaps & $16$ ($14$--$18$) & $2.0$ ($1.7$--$2.3$) & $0.45$ ($0.34$--$0.57$)\\
\quad matched gap by gap & $44$ ($34$--$52$) & $2.5$ ($1.9$--$2.9$) & $1.1$ ($0.75$--$1.9$)\\
iron $s\to d$ promotion energy & $45$ ($37$--$53$) & $5.3$ ($4.0$--$6.4$) & $2.3$ ($1.6$--$3.4$)\\
Compound~I total energy & $180$ ($141$--$216$) & $22$ ($17$--$30$) & $4.9$ ($3.5$--$7.4$)\\
\bottomrule
\end{tabular}
\end{table}

\section{Circuit-synthesis precisions}\label{app:precision}

To be comparable with the estimates in the literature, we report every Toffoli
count at the circuit-synthesis precisions $\chi=10$ and $\beta=20$ of
Ref.~\cite{Goings2022}, which costs its published active spaces at
$\lambda\approx470\,\mathrm{Ha}$ and $N=58$. Here $\chi$ is the number of bits
the coefficients of the linear combination are discretized to, and $\beta$ the
number of bits each of the $n=2N$ rotations of one walk step is synthesized
to. Neither enters $\lambda$, $L$ or $\Xi$, only the cost of realizing the walk
operator. Whether they suffice depends on $\lambda$: discretizing the
coefficients to $\chi$ bits displaces the encoded Hamiltonian by
$\sim\lambda\,2^{-\chi}$, and synthesizing the rotations to $\beta$ bits
displaces it by $\sim\lambda n\,2^{-\beta}$. Requiring each to stay below the
phase-estimation target $\Delta E$ gives
\begin{equation}
  \chi \gtrsim \log_2\!\frac{\lambda}{\Delta E}, \qquad
  \beta \gtrsim \log_2\!\frac{\lambda n}{\Delta E}.
  \label{eq:precision}
\end{equation}
Both grow only logarithmically, so one setting covers a wide range of
one-norms. Here $\lambda$ is $140$--$3600$ times the value the defaults were
chosen for.

Equation~\eqref{eq:precision} gives sufficient precisions,
not necessary ones. It bounds a worst case in which the individual errors add
coherently, so a bound exceeding $\Delta E$ shows only that the defaults are no
longer guaranteed at these one-norms, not that the actual error exceeds it. Keeping each contribution below $\Delta E$ also does not establish a total below it.
Table~\ref{tab:main} gives both settings for the Gram route, the second
column of each pair bracketing what the worst-case bound would cost.

The same arithmetic applied to the 58-orbital reference requires $\chi=19$ and
$\beta=26$, so the defaults miss Eq.~\eqref{eq:precision} there as well, and
the shortfall is a property of a convention every estimate shares rather than
of the full space.

The logical qubit counts do not move monotonically with the precision, because
the count is almost entirely one QROAM register. The select-swap QROM holds
$k_1$ copies of the rotation-angle output register in superposition, each of
$b=n\beta/2$ qubits, and $k_1b$ is $98.5\%$ of the count at cc-pVDZ and
$99.7\%$ at cc-pVQZ. The cost model fixes $k_1$ and $b$, and $k_1$ is always a
power of two. Raising $\beta$ adds
qubits to each copy and can shift $k_1$ to a different power of two, so the counts step rather than
scale.

We follow the standard cost model, which selects the $k_1$ that minimizes the
Toffoli count. Table~\ref{tab:qroam} carries the trade-off from that optimum
down to a single copy. Below the optimum each halving of $k_1$ halves the register and roughly doubles the QROAM
cost, which then dominates the walk step. A single copy leaves $2N$ system
qubits, the $n\beta/2$ qubits of one output register and about two hundred
ancillas, and costs a factor of $4.6$ in Toffoli gates at cc-pVDZ, $7.4$ at
cc-pVTZ and $9.9$ at cc-pVQZ. The single-copy cc-pVQZ count is the
$4.5\times10^{4}$ logical qubits that Section~\ref{sec:planewave} sets against
plane waves.

\begin{table}[htbp]\centering
\caption{The trade-off between logical qubits and Toffoli gates for the full
P450 spaces, Gram route, at $\tau_{\mathrm{DF}}=10^{-3}$ and
$(\chi,\beta)=(10,20)$. Each row caps the number $k_1$ of copies of the
rotation-angle output register. The last entry of each column is the
Toffoli-optimal setting of Table~\ref{tab:main}. Nothing else in the cost model
changes.}
\label{tab:qroam}
\footnotesize
\begin{tabular}{rrrrrrr}
\toprule
 & \multicolumn{2}{c}{cc-pVDZ ($N=500$)} & \multicolumn{2}{c}{cc-pVTZ ($N=1092$)}
 & \multicolumn{2}{c}{cc-pVQZ ($N=2043$)}\\
\cmidrule(lr){2-3}\cmidrule(lr){4-5}\cmidrule(lr){6-7}
$k_1$ & qubits & Toffoli & qubits & Toffoli & qubits & Toffoli\\
\midrule
$1$  & \num{11203} & $2.60\times10^{14}$ & \num{24243}  & $7.82\times10^{15}$ & \num{45173}   & $1.13\times10^{17}$\\
$2$  & \num{21203} & $1.38\times10^{14}$ & \num{46083}  & $4.01\times10^{15}$ & \num{86033}   & $5.71\times10^{16}$\\
$4$  & \num{41203} & $7.96\times10^{13}$ & \num{89763}  & $2.15\times10^{15}$ & \num{167753}  & $2.97\times10^{16}$\\
$8$  & \num{81203} & $5.67\times10^{13}$ & \num{177123} & $1.31\times10^{15}$ & \num{331193}  & $1.66\times10^{16}$\\
$16$ & ---         & ---                 & \num{351843} & $1.05\times10^{15}$ & \num{658073}  & $1.13\times10^{16}$\\
$32$ & ---         & ---                 & ---          & ---                 & \num{1311833} & $1.13\times10^{16}$\\
\bottomrule
\end{tabular}
\end{table}

\end{document}